%% file: arxiv.tex
\documentclass[11pt,a4paper]{article}

\usepackage[T1]{fontenc}
\usepackage[utf8]{inputenc}
\usepackage{mathptmx}                       
\usepackage[margin=2.5cm]{geometry}         
\usepackage{setspace}
\usepackage{amsmath,amsfonts,bm,amssymb}
\usepackage{graphicx}
\usepackage[usenames,dvipsnames]{xcolor}
\usepackage{siunitx}                        
\usepackage[super,sort&compress,comma]{natbib}
\usepackage[labelfont=bf,labelsep=space,font=small,singlelinecheck=false]{caption}
\usepackage[hidelinks]{hyperref}
\usepackage{doi}
\usepackage{authblk}
\usepackage{float} 
\usepackage{caption}
\usepackage{subcaption}
\DeclareCaptionLabelFormat{cont}{#1~#2 (continued)}
\usepackage{bibunits} 

\newif\ifshowguidance \showguidancetrue      

\newcommand{\vect}[1]{\mathbf{#1}}
\newcommand{\im}{\mathrm{i}}
\newcommand{\ee}{\mathrm{e}}
\newcommand{\rvec}{\mathbf{r}}
\newcommand{\kvec}{\mathbf{k}}

\newcommand{\Snote}[1]{\clearpage\section{#1}}

\title{\textbf{Symmetry-dependent multimode lasing in plasmonic moir\'e superlattices}}

\author[1]{Sioneh Eyvazi}
\author[1]{Lukas Freter}
\author[1]{Evgeny A. Mamonov}
\author[2]{Antti J. Moilanen}
\author[1,*]{P\"{a}ivi T\"{o}rm\"{a}}

\affil[1]{Department of Applied Physics, Aalto University School of Science, P.O. Box 15100, Aalto FI-00076, Finland}
\affil[2]{Center for Photonics Sciences, University of Eastern Finland, P.O. Box 111, Joensuu FI-80100, Finland}
\affil[*]{paivi.torma@aalto.fi}
\date{}

\begin{document}
\maketitle


\begin{bibunit}[naturemag]

\section*{Abstract}

While the twist angle is the primary control parameter in moir\'e photonics, the choice of twist center provides an independent geometric degree of freedom for engineering lattice symmetry. Here, we investigate multimode lasing in commensurate, in-plane plasmonic moir\'e superlattices formed from twisted honeycomb and kagome nanoparticle arrays at a fixed twist angle of $21.787^\circ$. By varying the twist center, we realize superlattices with $C_{2v}$, $C_{3v}$, and $C_{6v}$ point-group symmetries at a constant moir\'e period. We demonstrate that altering the point-group symmetry governs the lasing mode structure and dynamics, affecting polarization and first-order spatial coherence. Furthermore, single-pulse statistics indicate both gain competition and moir\'e-mediated intensity locking between distinct mode pairs. These results establish twist-center-controlled point-group symmetry as a versatile design parameter for tailoring active moir\'e photonic systems.


\section*{Introduction}

Periodicity plays a central role in determining the optical response of photonic systems. Combining multiple periodic structures introduces additional geometric degrees of freedom, opening new opportunities for engineering photonic states and light-matter interactions. A particularly powerful approach is provided by moir\'e nanostructures, which are formed by superimposing periodic lattices with a relative rotation and/or lateral translation. 
The resulting superlattice induces Brillouin-zone folding, enabling access to additional optical modes, while the moir\'e periodicity can be continuously tuned through the twist angle to tailor optical mode structures. Inspired by analogous developments in condensed matter systems, photonic twistronics has emerged as a rapidly growing field for manipulating light-matter interactions and realizing functionalities inaccessible in conventional periodic structures~\cite{zhangDielectricPhotonicMoire2026,oudichEngineeredMoirePhotonic2024,chenPerspectiveTwistedPhotonic2021}. 
Across a wide range of photonic platforms, moir\'e structures have been experimentally implemented to enable chiral light emission~\cite{gromykoUnidirectionalChiralEmission2024,wuChiralMetamaterialsMoire2018}, flat-band formation~\cite{jingObservationBlochFlatbands2025,saadiTailoringFlatbandDispersion2025,wangOneDimensionalMoireFlatBand2025,zamaniContrastEnhancedNonlinearImaging2026}, advanced beam shaping~\cite{quBeamShapingStacked2025,xuPolarizationmultiplexingMetasurfacesTunable2025}, and the generation of moir\'e optical fields such as optical skyrmion lattices~\cite{zhangObservationMoirePlasmonic2025,devFreespaceTwistronicsMoire2026}, among numerous other studies~\cite{sortinoLightmatterInteractionsLayered2025,tangWideAngleEmissionCylindrical,zhangDielectricPhotonicMoire2026,10.1021/acsaom.6c00471,ghoshBroadbandContentAdaptiveMoire2026, moire_BIC, photonic_moire}.



Recently, the concepts of twistronics have been extended to active photonic systems, where moir\'e superlattices are exploited to achieve coherent light generation through lasing
~\cite{wangChiralOrbitalLasing2026,kimLatticemismatchMoireLaser2026,luanReconfigurableMoireNanolaser2023,maoMagicangleLasersNanostructured2021,mouSymmetryEncodedMultiplexedLasing2026,raunGaNMagicAngle2023,wangLargeangleTwistedPhotonic2024,qianLasingMoireTrapped2024}. 
These studies have revealed that moir\'e superlattices can support a dense manifold of optical modes that leads to rich multimode lasing behaviour. However, this modal richness also complicates the interpretation of the emission characteristics and obscures the relationship between the underlying lattice geometry and the resulting lasing states. In particular, the role of lattice symmetry in governing the organization and selection of lasing modes remains to be established. Furthermore, experimental characterization of spatial coherence in moir\'e lasers is challenging owing to the multimode nature of the emission. 

Plasmonic nanoparticle arrays, which have recently been employed as moir\'e lasing architectures~\cite{arjasHighTopologicalCharge2024,fasanelliSymmetryDeterminedLasingIncommensurate2024,guanFarfieldCouplingMoire2023,tanSymmetryGuidedEngineeringPolarization2024,karademirLasingSlowPlasmon2015}, provide a promising platform for addressing these questions. Their surface lattice resonances (SLRs) combine strong sub-wavelength field confinement with long-range radiative coupling, giving rise to spatially extended photonic states whose dispersion can be readily engineered through planar lattice design~\cite{WANG2018303,kravets_plasmonic_2018,guo_lasing_2019}. To investigate the relationship between lattice symmetry and optical mode formation in such systems, commensurate moir\'e geometries are particularly attractive. At specific twist angles, the superimposed lattices recover long-range periodicity with an enlarged unit cell. This restored translational symmetry enables a transparent theoretical description based on the empty-lattice approximation (ELA)~\cite{kittelIntroductionSolidState2004, vaskinLightemittingMetasurfaces2019, cherquiPlasmonicSurfaceLattice2019} and the structure factor~\cite{kittelIntroductionSolidState2004,  vaskinLightemittingMetasurfaces2019,egamiBraggPeaksStructural2003} while preserving the essential physics of moiré superlattices. Crucially, the symmetry of a commensurate moir\'e lattice is not uniquely determined by the parent lattices alone; depending on the choice of twist center, honeycomb and kagome moir\'e lattices can realize distinct point groups, including $C_{2v}$, $C_{3v}$, and $C_{6v}$ symmetries~\cite{perkinsSymmetryPreservationCommensurate2025,crastodelimaDoubleFlatBands2019,wanHigherorderBandTopology2025}. While point-group symmetry is known to play a central role in determining electronic states in twisted condensed-matter systems, its influence on lasing mode selection and coherence formation in photonic moir\'e structures has not been established.


In this work, we study lasing in commensurate in-plane plasmonic moiré superlattices formed from twisted honeycomb and kagome nanoparticle lattices at a twist angle of $21.787^\circ$, corresponding to the smallest possible nontrivial moir\'e unit cell.
By varying the twist center, we realize moiré lattices with $C_{2v}$, $C_{3v}$, and $C_{6v}$ point-group symmetries and demonstrate that symmetry profoundly modifies the multimode lasing response. The resulting lasing patterns are characterized through real-space and momentum-space imaging, polarization-resolved measurements, and spatial coherence (first-order correlation) measurements. By analyzing single-pulse realizations of the multimode emission, we find pronounced pulse-to-pulse intensity correlations between distinct pairs of lasing modes. Our results establish symmetry as a key design parameter in plasmonic moiré lasers and provide new routes for controlling coherent light generation in twisted photonic systems.

\section*{Results}
\label{sec:results}

\subsection*{Symmetry design of in-plane moir\'e lattices}
In moir\'e superlattices, the twist angle serves as the primary geometric control parameter. However, an additional geometric degree of freedom arises from the choice of twist center. This effect is well-established in commensurate atomic bilayers~\cite{crastodelimaDoubleFlatBands2019,wanHigherorderBandTopology2025,perkinsSymmetryPreservationCommensurate2025}, where the energetically preferred stacking configuration selects the twist center and thus generally prevents independent tuning. By contrast, in lithographically defined photonic lattices, the twist center can be treated as an independent design variable. Accordingly, in the following, we keep the twist angle, moir\'e period, and nanoparticle geometry fixed, and vary only the twist center.

\begin{figure}[H]
  \centering
  \includegraphics[width=16cm]{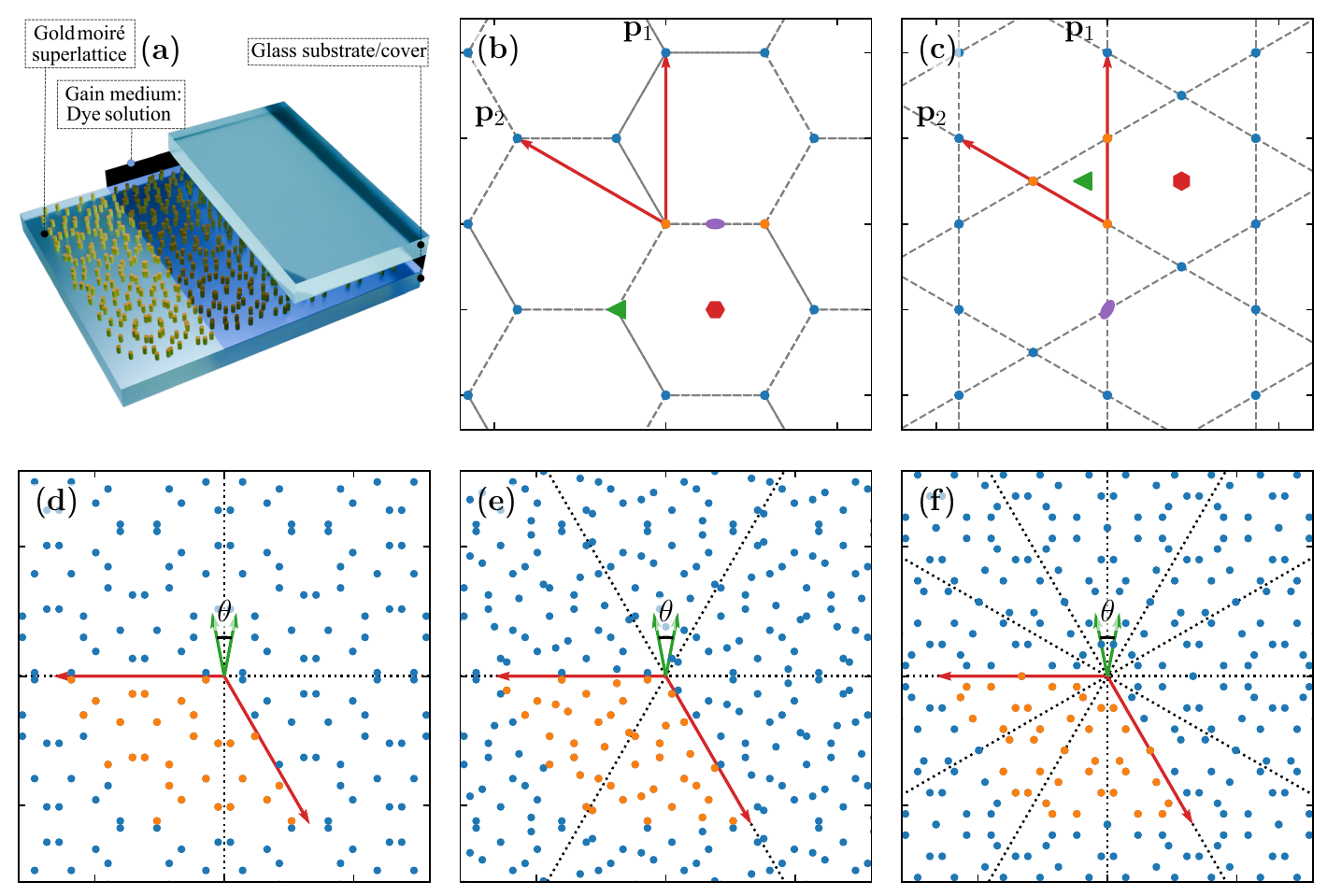}
  \caption{(a) Schematic of the in-plane moir\'e nanoparticle arrays. (b) Honeycomb lattice with lattice vectors $\mathbf{p}_1,\mathbf{p}_2$ of magnitude $p$. The unit cell is marked with orange dots, and twist centers resulting in $C_{2v}, C_{3v}$, and $C_{6v}$ symmetry are indicated with a purple ellipse, a green triangle, and a red hexagon, respectively. The gray dashed lines are guides for the eye. (c) Same as (b) but for the kagome lattice. (d) Moir\'e structure with $C_{2v}$ symmetry resulting from two honeycomb lattices with a relative twist of $21.787^\circ$ about an axis given by the purple ellipse in (b). The moir\'e lattice vectors are indicated with red arrows, and the rotated lattice vectors of the parent lattices $R(\pm\theta/2)\vect{p}_1$ are indicated with green arrows. The unit cell is marked in orange, and the two mirror axes are shown as black dotted lines. (e) Same as (d) but for a kagome lattice with a twist about the axis given by the green triangle in (c), resulting in $C_{3v}$ symmetry. (f) Same as (e), but with a twist about the axis given by the red hexagon in (c), resulting in $C_{6v}$ symmetry.}
  \label{fig:intro_lattice}
\end{figure}

Our in-plane moir\'e structures are formed by superimposing two triangular arrays of gold nanoparticles with lattice basis vectors
\begin{equation}
    \mathbf{p}_1=p\begin{pmatrix}
        0\\1
    \end{pmatrix},\quad 
    \mathbf{p}_2 = \frac{p}{2}\begin{pmatrix}
        -\sqrt{3}\\1
    \end{pmatrix},
\end{equation}
and periodicity $p=896\,\mathrm{nm}$ rotated by a relative twist angle of $\theta=21.787^\circ$.
The parent periodicity is chosen to support lasing at the $M$-points of the single-layer lattice.
This twist angle yields a commensurate moir\'e superlattice with the smallest possible periodicity of $P_{m}=\sqrt{7}p=2.37\,\mathrm{\mu m}$,  corresponding to a reciprocal lattice vector magnitude of $G_m=\frac{4\pi}{\sqrt{3}P_{m}}=3.06\,\mu\mathrm{m}^{-1}$ (see Supplementary Information S1).
We adopt the convention that the first lattice (hereafter, parent lattice A) is rotated clockwise by $\theta/2$, whereas the second lattice (parent lattice B) is rotated counterclockwise by $\theta/2$. 
The gold nanoparticle arrays are fabricated on a glass substrate and immersed in a dye (IR-140, 10\,mM) solution gain medium, which is optically pumped by a circularly polarized femtosecond-pulsed laser.
A schematic of the resulting in-plane moir\'e nanostructure is presented in Fig.~\ref{fig:intro_lattice}(a). 

Two parent lattices sharing this underlying triangular Bravais lattice—namely, honeycomb and kagome lattices—are considered, as shown in Fig.~\ref{fig:intro_lattice}(b,c). The unit-cell basis sites are marked by orange dots, and the primitive lattice vectors are indicated by red arrows. At a fixed twist angle of $21.787^\circ$, selecting three distinct high-symmetry twist centers (highlighted by a purple ellipse, a green triangle, and a red hexagon) gives rise to commensurate moir\'e superlattices exhibiting $C_{2v}$, $C_{3v}$, and $C_{6v}$ point-group symmetries, respectively.

In the following, we study in detail the lasing characteristics of the honeycomb moir\'e superlattice with $C_{2v}$ symmetry (Fig.~\ref{fig:intro_lattice}(d)) and the kagome superlattices with $C_{3v}$ and $C_{6v}$ symmetries (Fig.~\ref{fig:intro_lattice}(e,f)).

\subsection*{Lasing modes in \texorpdfstring{$C_{2v}$}{C2v} symmetric moir\'e lattices}
\begin{figure}[H]
  \centering
  \includegraphics[width=16cm]{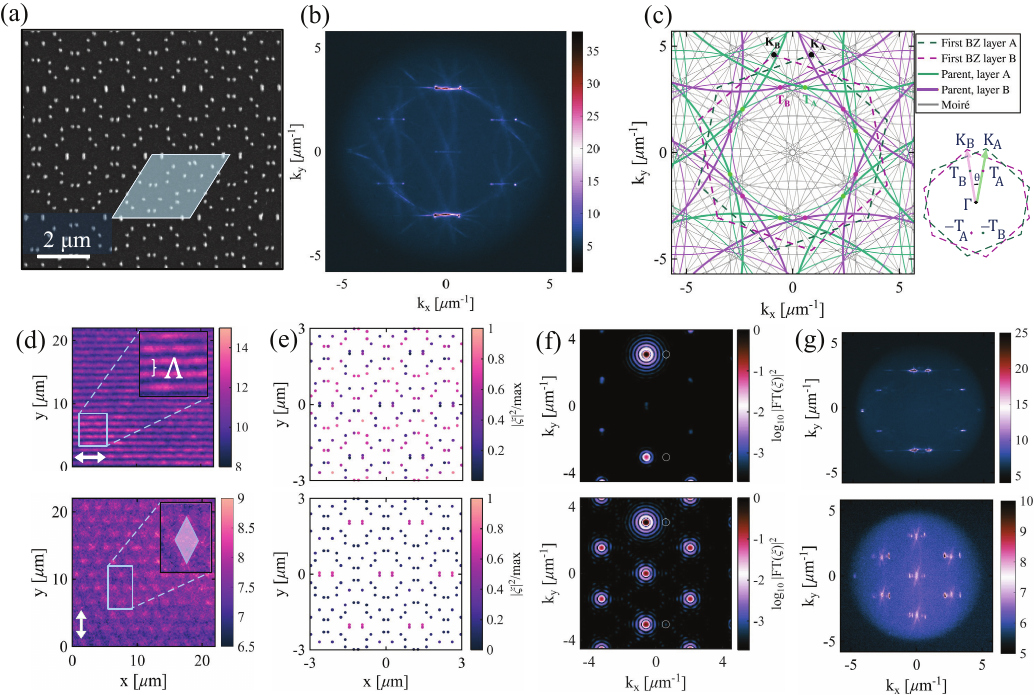}
  \caption{Polarization-dependent lasing with $C_{2v}$ symmetry in a moir\'e superlattice formed by two honeycomb parent nanoarrays. (a) SEM image of the moiré lattice. A transparent blue rhombus marks the moir\'e unit cell. (b) Two-dimensional reciprocal-space distribution of the lasing emission at a pump fluence of $0.326\,\mathrm{mJ/{cm}^2}$. The pump lasing was circularly polarized. (c) The ELA mode calculated for energy $1.417\,\mathrm{eV}$. The legend shows the modes arising from lattice A and lattice B marked by green and magenta lines, respectively. The moir\'e-induced modes are shown with gray lines. The inset shows a schematic of the honeycomb parent-lattice Brillouin zones, with the $T$-points marked in dark green and pink, corresponding to lattices A and B, respectively. The twist angle between them is $21.787^\circ$. (d) Real-space image of lasing emission transmitted through a linear polarizer with horizontal (upper panel) and vertical (lower panel) orientation at pump fluence of $0.326\,\mathrm{mJ/{cm}^2}$. A linear polarizer is placed in the detection path; inset arrows indicate the analyzed polarization direction. The distance between the horizontal stripes in the upper panel, denoted by $\Lambda$, and the unit cell of the periodic intensity distributions in the lower panel, marked by a transparent white diamond, are displayed in the insets as zoomed-in views. (e) Real-space and (f) momentum-space maps of the CDA calculation for horizontal (upper panels) and vertical (lower panels) linear polarization, showing the intensity $|\xi|^2$ across the array and the Fourier transform of the real-space, $\log |\mathrm{FT}(\xi)|^2$, respectively, where $\xi$ is the real-space amplitude. (g) Polarization-resolved 2D momentum-space for the transmitted lasing emission at a pump fluence of $0.326\,\mathrm{mJ/{cm}^2}$ for horizontal (upper panel) and vertical (lower panel) polarization.
  } 
  \label{fig:HC_C2}
\end{figure}

We first investigate the lasing characteristics of the honeycomb moir\'e superlattice with $C_{2v}$ symmetry, as shown in Fig.~\ref{fig:intro_lattice}(d).
For a single honeycomb lattice, lasing has previously been reported at different high-symmetry points~\cite{guo_lasing_2019,juarezMPointLasingHexagonal2022}; for completeness, we provide the lasing pattern of our single honeycomb parent lattice in Supplementary Information S2.
From the scanning electron microscope (SEM) image of the moir\'e lattice in Fig.~\ref{fig:HC_C2}(a), we observe that closely spaced nanoparticles from the two parent lattices merge into fused particles elongated along the $y$ direction, with a length of $198\,\mathrm{nm}$, introducing local structural anisotropy to the system. The momentum-space ($k$-space) emission pattern and the modes calculated from the ELA at $1.417\,\mathrm{eV}$ are shown in Fig.~\ref{fig:HC_C2}(b) and Fig.~\ref{fig:HC_C2}(c), respectively. 
We distinguish ELA modes originating from the individual parent lattices (A and B, green and magenta solid lines) from ELA modes that appear only in the combined moir\'e superlattice (gray lines).

The predominant lasing points are labeled $\pm T_A, \pm T_B$, which do not coincide with any high-symmetry points of the lattice (mode crossings away from high-symmetry points along the parent $\Gamma-K$ lines are referred to as $T$-points~\cite{zhengCircularlyPolarizedPolariton2026,sakodaOpticalPropertiesPhotonic2005}).
At the $\pm T_A$ and $\pm T_B$ points, four ELA modes intersect: three originating from the respective parent lattice (A or B), and one pure moir\'e mode.
Within the parent Brillouin zones, the $T_A$ and $T_B$ points lie at approximately $2/3$ of the $\Gamma-K$ distance; accounting for the twist angle of $21.781^\circ$, they are located at $(k_x,k_y)\approx(\pm 0.56,\pm 3.06)~\mu\mathrm{m}^{-1}$, as illustrated schematically in Fig.~\ref{fig:HC_C2}(c).



To explain the observed $k$-space lasing pattern, we introduce the structure factor of the ELA modes, defined as~\cite{egamiBraggPeaksStructural2003,vaskinLightemittingMetasurfaces2019}
\begin{equation}
    S(\mathbf{K}_{ij}) = \frac{1}{N^2}\left\vert\sum_{n=1}^N\ee^{\im \rvec_n\cdot \vect{K}_{ij}}\right\vert^2,\label{eq:SS}
\end{equation}
where $\mathbf{K}_{ij}=i\mathbf{G}_1+j\mathbf{G}_2,\,i,j\in\mathbb Z$ denotes a reciprocal lattice vector with $|\vect{G}_{1,2}|=G_m$, $N$ is the number of particles per unit cell, and $\rvec_n$ are the particle positions within the unit cell. 
Intuitively, Eq.~\eqref{eq:SS} quantifies the scattered intensity arising from the interference of fields radiated by all particles within a unit cell. Because the structure factor of the parent lattice modes is typically orders of magnitude larger than that of the pure moir\'e modes (see Supplementary Information S1), we expect lasing to be favored at intersections of parent lattice modes. 
As shown in Fig.~\ref{fig:HC_C2}(b,c), each of the six first-order moir\'e $\Gamma$-points ($\Gamma_m$-points hereafter) is surrounded by two mode crossings of three parent modes, yet lasing occurs exclusively at the marked $\pm T_{A,B}$ -points along the horizontal direction at an energy of $1.417\,\mathrm{eV}$. This selectivity reflects the $C_{2v}$ symmetry of the moir\'e superlattice—characterized by mirror axes at $0^\circ$ and $90^\circ$, consistent with lasing occurring selectively at the marked $T$-points.  In the next section, we show that shifting the twist center to alter the moir\'e point-group symmetry yields qualitatively distinct lasing patterns.
Furthermore, tuning the parent lattice periodicity shifts the spectral alignment between the ELA mode intersections and the dye gain maximum, enabling lasing at alternative 
reciprocal-space crossings, as shown in Supplementary Information S7 and S8 for the kagome and honeycomb moir\'e lattices, respectively.

The polarization dependence of the emission is investigated by placing a linear polarizer in the detection path. 
The real-space and $k$-space lasing emission is measured with the polarizer oriented horizontally and vertically, as indicated by the white arrows in Fig.~\ref{fig:HC_C2}(d). In the real-space lasing emission through a horizontal polarizer, the lattice is spatially extended and the spacing between horizontal intensity stripes, as shown in Fig.~\ref{fig:HC_C2}(d) upper panel,  $\Lambda \approx 1.03~\mu\mathrm{m}$, corresponds directly to the moir\'e reciprocal vector $2 G_m= 6.12~\mu\mathrm{m}^{-1}$ via $\Lambda=\frac{2\pi}{2G_m}$. This observation, together with the triangular spatially localized intensity distribution exhibiting moir\'e periodicity of $2.37\,\mathrm{\mu m}$, shown in the lower panel of Fig.~\ref{fig:HC_C2}(d), is consistent with the measured lasing emission in the corresponding $k$-space and provides evidence for moir\'e-induced coupling in the system.

For horizontal polarization, the lasing patterns in the $k$-space, as displayed in Fig.~\ref{fig:HC_C2}(g) (upper panel), closely resemble the one observed without a polarizer (Fig.~\ref{fig:HC_C2}(b)), indicating that the dominant emission is horizontally polarized. These nearly degenerate modes occur at an energy of approximately $1.42\,\mathrm{eV}$. By contrast, for vertical polarization, lasing occurs predominantly at the $\Gamma_m$ points at a higher energy of approximately $1.43\,\mathrm{eV}$.
The ELA mode calculations at these two energies are shown in the Supplementary Information S4. Consistently, the Fourier transform of the corresponding real-space polarization-resolved images reveals a match with the $k$-space observation (see Supplementary Information S6 for more details).

Figures~\ref{fig:HC_C2}(e,f) present coupled-dipole approximation (CDA) calculations for the moir\'e lattice in real space and momentum space, respectively.
 The calculated real-space emission intensity maps show that, under vertical polarization (lower panel), the optical field is predominantly localized on the fused particles, while for horizontal polarization the field is more evenly spread. The far-field emission patterns $\log |\mathrm{FT}(\xi)|^2$, obtained by taking the Fourier transform of the real-space field amplitude $\xi$, are in good agreement with the experimental observations in Figure~\ref{fig:HC_C2}(g). The extinction spectra extracted at a fixed value of $k_y=3.06~\mu\mathrm{m}^{-1}$, where the $T$-point modes appear, showing agreement with the lasing energy spectra, are presented in Supplementary Information S11.
For $C_{2v}$-symmetric kagome moir\'e lattices, the lasing behaviour is qualitatively similar to that of the $C_{2v}$ honeycomb moir\'e lattice, except that the mirror axes are oriented at $30^\circ$ and $120^\circ$ and the emission does not exhibit horizontal or vertical polarization selectivity (for details, see Supplementary Information S3).

\begin{figure}[H]
  \centering
  \includegraphics[width=12cm]{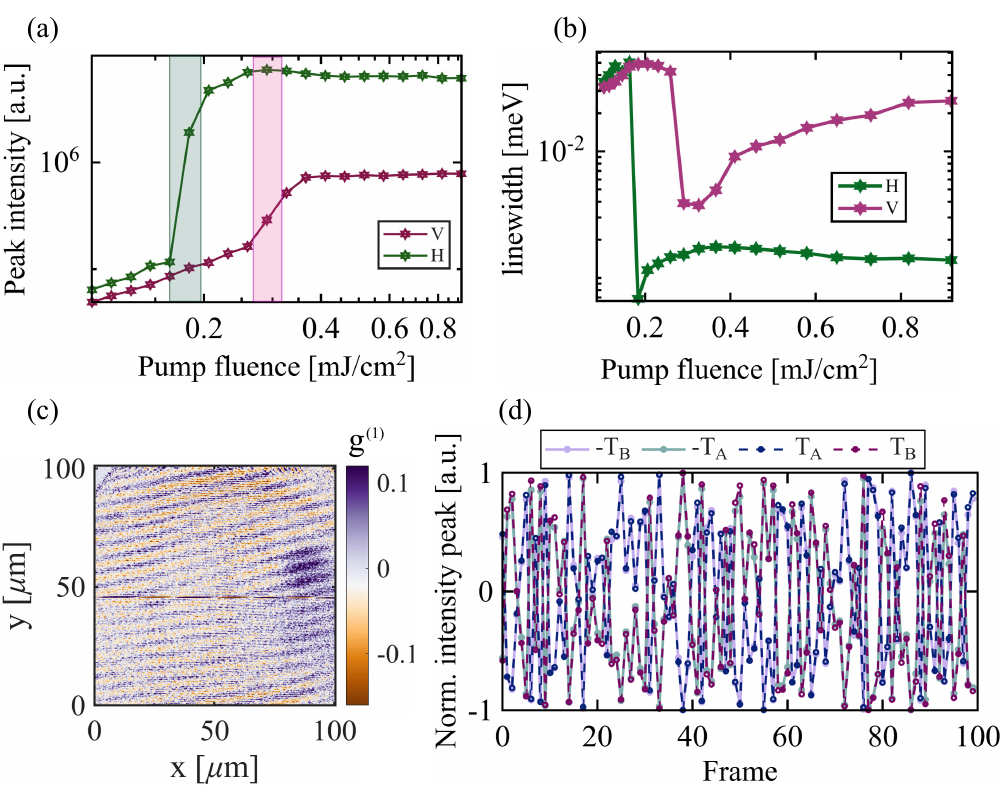}
  \caption{Lasing characteristics and spatial coherence in moir\'e superlattices formed by the integration of two honeycomb parent nanoarrays. (a) Lasing peak emission intensity and (b) lasing mode linewidth as functions of pump fluence for vertical and horizontal polarization marked by dark pink and green colors, respectively. The transparent green and pink rectangular regions in (a) show the threshold of lasing for horizontal and vertical detection polarization, respectively. (c) First-order spatial coherence in real space. The color scale represents the real component of the first-order coherence function between the field at \((x,y)\) and its mirror-inverted counterpart at \((x,-y)\). The time-averaged coherence measurement is obtained by averaging over 300 excitation pulses. (d) Shot-to-shot intensity correlations. Panels (c) and (d) were acquired at a pump fluence of \(0.2\,\mathrm{mJ/cm^2}\).}
  \label{fig:lasing_Coh}
\end{figure}

Figure~\ref{fig:lasing_Coh}(a) presents two distinct lasing thresholds for horizontal and vertical detection polarizations, indicated by the pink and green markers, respectively. The horizontally polarized component exhibits a lower threshold, whereas lasing in the vertically polarized component occurs only at higher pump fluences.
Furthermore, the linewidth evolution of the modal peaks shown in Fig.~\ref{fig:lasing_Coh}(b) demonstrates that in both polarization channels the emission linewidth is broad at low pump fluences and narrows sharply at the respective lasing threshold. Moreover, the first-order spatial coherence of the lasing emission is measured by acquiring real-space interference patterns with a Michelson interferometer incorporating a retro-reflector, revealing pronounced interference fringes across the moir\'e array for pump fluences above the lasing threshold (see also time-averaged coherent emission for different periodicities in honeycomb and kagome lattices in Supplementary Information S9).

To study potential correlations between the lasing modes, we recorded 100
consecutive single-pulse images just above threshold without a polarizer in the detection path. Figure~\ref{fig:lasing_Coh}(d) shows the normalized peak emission intensities from the four dominant lasing sites indicated in Fig.~\ref{fig:HC_C2}(c). The data reveal that $T_A$ and $-T_B$ (and, equivalently, $T_B$ and $-T_A$) exhibit intensity locking and strong positive correlation, which we attribute to coupling mediated by the moir\'e reciprocal-lattice scattering vector ($2G_m$). In contrast, the pairs $T_A$ and $T_B$ (and $-T_A$ and $-T_B$) display pronounced anti-correlation on a pulse-to-pulse basis, attributed to gain competition.

\subsection*{Lasing modes in \texorpdfstring{$C_{3v}$ and $C_{6v}$}{C3v C6v} symmetric moir\'e lattices}

\begin{figure}[H]
  \centering
  \includegraphics[width=16cm]{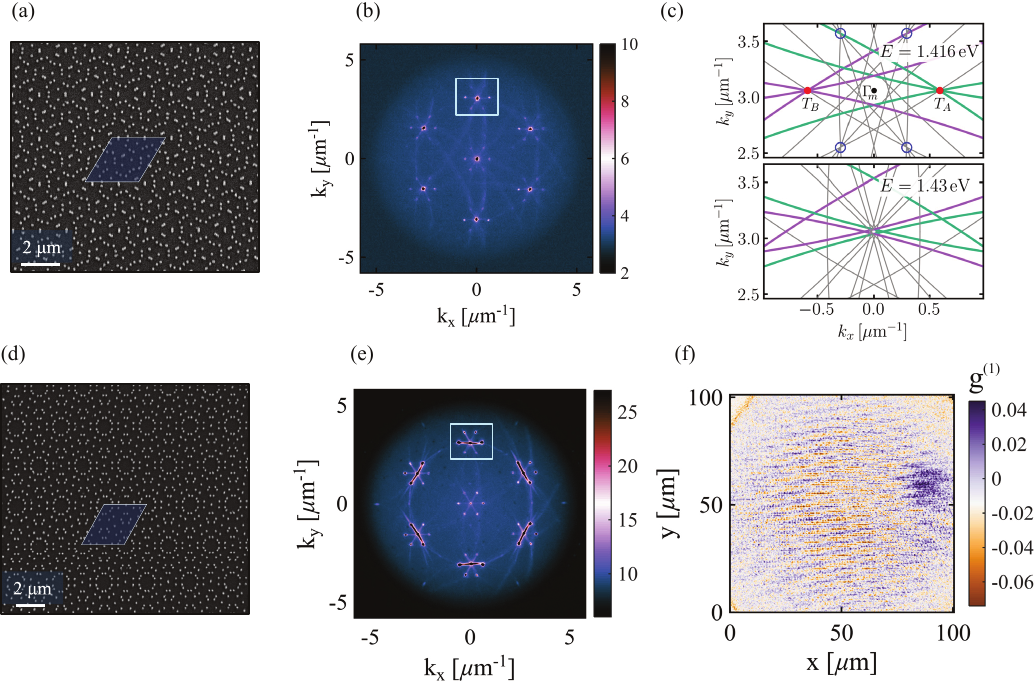}
  \caption{Lasing emission in $C_{3v}$ and $C_{6v}$ symmetric kagome moir\'e lattices. (a) SEM image with the moir\'e unit cell marked by a blue transparent rhombus and (b) momentum-space lasing emission of the $C_{3v}$-symmetric moir\'e lattice at a pump fluence of $0.76\,\mathrm{mJ/{cm}^2}$. (c) ELA modes in the vicinity of a first-order $\Gamma_m$-point at two different energies. The calculated region is marked by light blue boxes on $k$-space images. In the upper panel, the two $T$-points are marked with red dots, together with the additional mode crossings (marked by blue circles) forming a hexagon. (d) SEM image, (e) momentum-space lasing emission at pump fluence of $0.734\,\mathrm{mJ/{cm}^2}$, and (f) real-space spatial coherence interference of the $C_{6v}$-symmetric moir\'e lattice taken at pump fluence of $0.26\,\mathrm{mJ/{cm}^2}$. }
  \label{fig:C3_C6_KG}
\end{figure}

We next examine moir\'e superlattices with $C_{3v}$ and $C_{6v}$ point-group symmetries by shifting the twist center.
Because lasing was more pronounced in kagome moir\'e structures compared to honeycomb structures, we focus here on the kagome lattices, while the lasing patterns of the $C_{3v}$- and $C_{6v}$-symmetric honeycomb moir\'e lattices are presented in the Supplementary Information S5.
When the twist center lies on a triangular plaquette of the kagome lattice (indicated by the green triangle in Fig.~\ref{fig:intro_lattice}(c)), the emergent point-group symmetry is $C_{3v}$, featuring three mirror planes oriented at $0^\circ$, $60^\circ$, and $120^\circ$. At the commensurate twist angle of $21.787^\circ$, each moir\'e unit cell contains six fused particles, as seen in the SEM image in Fig.~\ref{fig:C3_C6_KG}(a); these fused particles are anisotropic and aligned along three equivalent orientations separated by $60^\circ$. Momentum-space measurements, as shown in Fig.~\ref{fig:C3_C6_KG}(b), reveal that lasing occurs predominantly in the vicinity of $\Gamma_m$-points at an energy of $1.43\,\mathrm{eV}$.
In Fig.~\ref{fig:C3_C6_KG}(c), we show the ELA modes in a region around the $\Gamma_m$-point indicated with a light blue box in Fig.~\ref{fig:C3_C6_KG}(b) at two different energies.
From the lower panel at an energy of $E=1.43\,\mathrm{eV}$, we see that there are multiple mode crossings close to the $\Gamma_m$-point, enabling competition among these modes within a narrow energy range.
These closely spaced modes cannot be individually resolved in Fig.~\ref{fig:C3_C6_KG}(b) due to the resolution limitation of the setup. However, a pronounced mode blinking observed in pulse-to-pulse measurements supports the presence of multiple competing lasing modes (see supplementary Information video). This multimode competition effectively suppresses spatial coherence in time-averaged measurements, resulting in the reduction of interference fringe contrast in real-space interferometry. 
Another interesting feature observed in Fig.~\ref{fig:C3_C6_KG}(b) is that each $\Gamma_m$-point is surrounded by six points of higher emission, arranged in a hexagon, with an energy of approximately $1.416\,\mathrm{eV}$.
The ELA calculation at that energy (see Fig.~\ref{fig:C3_C6_KG}(c), upper panel) shows that there are indeed six points arranged in a hexagon where four ELA modes cross; two of these modes are the previously introduced $T$-points marked with red dots, and the other four modes are marked with blue circles.


Positioning the twist axis at the center of a kagome hexagon (indicated by the red hexagon in Fig.~\ref{fig:intro_lattice}(c)) yields a superlattice with $C_{6v}$ point-group symmetry.
Accordingly, the $k$-space lasing pattern shown in Fig.~\ref{fig:C3_C6_KG}(e) exhibits sixfold-symmetric directional emission that reflects the higher lattice symmetry. 
We still see strong emission near the $\Gamma_m$-points at $1.43\,\mathrm{eV}$, as well as from the six modes arranged in a hexagon at $1.416\,\mathrm{eV}$.
In contrast to the $C_{3v}$ case, the hexagon modes have higher intensity in the $C_{6v}$ case, and we clearly see that there are two dominant modes per hexagon, namely the $T$-points corresponding to crossings of three parent modes and one moir\'e mode.
This is consistent with the fact that the hexagon modes marked with blue circles in Fig.~\ref{fig:C3_C6_KG}(c), upper panel, consist of three of four moir\'e modes, which are much stronger in the $C_{6v}$ kagome compared to the $C_{3v}$ kagome (see Supplementary Figure S1.3).
We provide the real-space lasing intensity distribution and the corresponding Fourier transform for each real-space image in Supplementary Information S6. The real-space interference measurements in Figure~\ref{fig:C3_C6_KG}(f) demonstrate spatially coherent emission in real space for the $C_{6v}$-symmetric kagome moir\'e lattice. In addition, comparison of the mode correlations in the present lattice with those of the $C_{2v}$-symmetric honeycomb lattice shown in Fig.~\ref{fig:lasing_Coh}(d) indicates the mode locking between the $\pm T_A$ and $\mp T_B$ modes along all six propagation directions (see Supplementary Information S12; also see for honeycomb $C_{3v}$ and $C_{6v}$-symmetric in S13 and S14, respectively).

\section*{Discussion}
In this study, we introduced in-plane plasmonic moir\'e superlattices with tunable point-group symmetry derived from honeycomb and kagome parent lattices. By varying the location of the twist center at a fixed commensurate twist angle, we realized moir\'e nanostructures exhibiting $C_{2v}$, $C_{3v}$, and $C_{6v}$ symmetries and investigated their multimode lasing behaviour. Our experimental observations together with ELA and CDA calculations provide direct evidence for hybrid moir\'e-mediated coupling across the superimposed lattices.

For the $C_{2v}$-symmetric moir\'e superlattice, lasing occurs predominantly in vertical ($k_y$) directions with a finite spread along the horizontal ($k_x$) direction, originating from modes localized near the $T$-points of the parent lattices. CDA calculations confirm a hybridization mechanism in which $T$-point modes are coupled via moir\'e-mediated scattering that links $k_y$ and $-k_y$ states across $2G_m$. This moir\'e-enabled coupling promotes delocalization of the $T$-point modes across both parent sublattices—a feature that collapses into a single uncoupled resonance if one parent layer is removed—and produces the characteristic horizontal intensity stripes observed in real-space emission. 
Single-pulse intensity statistics further corroborate this picture: pairs connected by the $2G_m$ moir\'e scattering vector ($T_A$ and $-T_B$, or $T_B$ and $-T_A$) exhibit pronounced positive intensity locking from pulse to pulse, whereas uncoupled pairs ($T_A$ and $T_B$) show strong anti-correlation, attributed to competitive gain depletion. In addition, vertically polarized lasing emission emerges at the $\Gamma_m$-points and is associated with field localization on the elongated fused nanoparticles. Extending this $C_{2v}$ design to the kagome parent lattice, which has a higher particle density per unit cell and lacks fused nanoparticles, yields analogous $T$-point lasing and moir\'e-induced coupling, while emission near the $\Gamma_m$-points remains weak at $1.43\,\mathrm{eV}$.

Modifying the twist center to realize $C_{3v}$ symmetry shifts lasing predominantly to the vicinity of the $\Gamma_m$-points, where multiple modes cross near $1.43\,\mathrm{eV}$. The resulting competition among closely spaced modes within a narrow spectral window is likely the cause of the suppressed first-order spatial coherence across the array. By contrast, when the twist center is chosen to establish $C_{6v}$ symmetry, higher-fluence pumping yields directional lasing from both the first-order $\Gamma_m$-points and six symmetry-related $T$-points arranged hexagonally around each $\Gamma_m$-point. Notably, this $C_{6v}$-symmetric emission preserves first-order spatial coherence despite its multimode character, suggesting that higher lattice symmetry can stabilize coherent multimode lasing.

A central design implication of our findings is that while the structure factors of pure moir\'e modes are typically small, hybridization with high-structure-factor parent modes under specific point-group symmetry constraints can nonetheless drive strong, directional lasing involving these modes. Beyond modifying the static photonic band structure, our results point toward a broader physical picture in which the moir\'e superlattice acts as a symmetry-defined coupling network for active lasing states. Whereas uncoupled parent lattices support independent resonances, twisting introduces moir\'e reciprocal-lattice scattering vectors that can bridge otherwise distinct lasing channels. Depending on the resulting point-group symmetry ($C_{2v}$, $C_{3v}$, or $C_{6v}$), distinct coupling topologies emerge, shaping the mode competition, spatial coherence, and pulse-to-pulse intensity correlations of the collective lasing emission. 
Our single-shot measurements indicate intensity locking and gain competition between specific mode pairs, while the observation of spatial coherence in time-averaged interferograms demonstrates the emergence of a coherent multimode lasing state. 
The ability to tailor both polarization states and inter-mode correlations through twist-center symmetry, combined with advances such as active plasmonic lattice device control~\cite{moilanen_electrical_2025,dorey_transferable_2025}, opens new avenues for reconfigurable nanolasers, optical switching, and polarization-encoded photonic communication.

\section*{Materials and methods}

\subsection*{Fabrication of in-plane moir\'e nanostructure }
Single-layer moir\'e structures offer a simplified fabrication route, as they can be patterned using a single lithographic exposure, eliminating the need for precise interlayer rotational and translational alignment. Consequently, many studies have been conducted to merge two parent lattices in a single layer~\cite{fasanelliSymmetryDeterminedLasingIncommensurate2024,maoMagicangleLasersNanostructured2021,luanReconfigurableMoireNanolaser2023,lubinQuasiperiodicMoirePlasmonic2013,lubinHighRotationalSymmetryLattices2012,wuTunableMultibandMetasurfaces2015}.
However, superimposing two parent lattices within the same plane can lead to partial or complete overlap between particles, resulting in fused structures. This coplanar arrangement also maximizes the spatial overlap of the particles' near-field responses, potentially enhancing their electromagnetic coupling. Therefore, one
fabrication challenge is handling the overlaps between particles over dense areas and avoiding double exposure, which could otherwise lead to excessive exposure doses and distort the resulting structures.\\
Here, we use kagome and honeycomb lattices as parent lattices, which are rotated by $+\theta/2$ and $-\theta/2$ from the same reference, giving a relative twist $\theta$.
The periodicity of the parent lattices is chosen such that the mode crossings at the $M$-points match the maxima of the dye (IR-140) emission.  The nearest neighbor interparticle distances for kagome and honeycomb parent lattices are $448\,\mathrm{nm}$ and  $517\,\mathrm{nm}$, respectively. Thus, the resulting moir\'e  periodicity is approximately 2.37~$\mu$m. The nanoparticles are cylinder-shaped with a diameter of $100\,\mathrm{nm}$ and a height of $50\,\mathrm{nm}$.
The moir\'e nanostructures were fabricated through a single pattern file that merged two parent lattices with the chosen twist angle. Therefore, the process was done by single-exposure electron-beam lithography. A positive electron-beam resist (PMMA~A4) was spin-coated onto a borosilicate glass substrate. Following exposure, the resist was developed in a 1:3 (v/v) mixture of methyl isobutyl ketone (MIBK) and isopropanol to transfer the pattern into the resist layer. To improve film adhesion, a $3\,\mathrm{nm}$ titanium adhesion layer was deposited prior to gold evaporation. Finally, the sample underwent lift-off by immersion in acetone overnight.

\subsection*{Lasing and spatial coherence measurements}
For lasing measurements, the moir\'e sample was covered with a dye solution contained in a chamber formed using a silicon spacer and an additional glass coverslip. The dye solution with a concentration of $10\,\mathrm{mM}$ was prepared by dissolving IR-140 dye powder in a dimethyl sulfoxide (DMSO): benzyl alcohol (BA) mixture. In order to make a homogeneous medium, the ratio of DMSO:BA 1:2 solution was selected to achieve a refractive index close to that of the glass substrate ($\approx 1.52$). 
The dye solution was excited using a femtosecond Ti:sapphire laser (Spectra-Physics Solstice Ace with a central wavelength of $800~\mathrm{nm}$ ($1.55~\mathrm{eV}$), a pulse duration of $100\,\mathrm{fs}$, and repetition rate $1\,\mathrm{kHz}$. The pump beam was circularly polarized, with a measured degree of circular polarization of $43.8\%$. Lasing emission was characterized using an angle-resolved Fourier spectroscopy setup with a spectral resolution of 0.6~nm. Further details of the experimental configuration, including a schematic of the setup, are provided in the Supplementary Information S10.\\

The spatial coherence measurements were done through a Michelson interferometer setup equipped with a retro-reflector, shown in the Supplementary Information S10. The roof-mirror ridge was oriented in the horizontal direction relative to the mirror axes of different symmetry lattices provided in Fig.~\ref{fig:intro_lattice}. Therefore, it compares the field at $(x,y)$ with the field at $(x,-y)$.
For each sample, three measurements were acquired: (1) the real-space emission intensity with the retro-reflector arm blocked, denoted $I_m$; (2) the intensity with the movable-mirror arm blocked, denoted $I_r$; and (3) the two-beam interference image, denoted $I$. To construct the coherence images, the background signal was subtracted from all three measurements, and the resulting data is the real part of a two-beam interference model
\begin{equation}
    g= \frac{I - I_\mathbf{r} - I_\mathbf{m}}{2\sqrt{I_\mathbf{r}\,I_\mathbf{m}}}.
\end{equation}
\\

\subsection*{Coupled dipole approximation}
We used CDA\cite{yurkin_discrete_2007,markelExtinctionScatteringAbsorption2019,martikainenCoupledDipoleApproximation2017} for calculating the angle-resolved extinction spectra and the dipole moment distribution in real space. The dipole moments were further used to calculate the two-dimensional $k$-space distributions through Fourier transform. The nanoparticles were modeled as cylinders with a $50\,\mathrm{nm}$ radius and  $50\,\mathrm{nm}$ thickness, and the lattices contained approximately 4500 particles for the honeycomb moir\'e superlattice. The polarizability of a single nanoparticle is calculated by approximating the shape with an ellipsoid and applying the modified long-wavelength approximation to take into account retardation effects~\cite{martikainenCoupledDipoleApproximation2017}. The permittivity of gold was taken from tabulated values (Johnson \& Christy~\cite{johnsonOpticalConstantsNoble1972}).

\subsection*{Data availability}

\medskip
\noindent The data that support the findings of this study are available from the corresponding author upon reasonable request.

\renewcommand{\refname}{References}
\putbib[refs_combined3]
\end{bibunit}
\nocite{}

\section*{Acknowledgments}
The work was supported by the Jane and Aatos Erkko Foundation and the Technology Industries of Finland Centennial Foundation as part of the Future Makers funding program, by the Research Council of Finland under project number 374169, fellowship number 368244, and through the Finnish Quantum Flagship project 358877, and is part of the Finnish Centre of Excellence in Quantum Materials (QMAT). 
We also acknowledge the Flagship for Photonics Research and Innovation (PREIN) decision numbers Research Council of Finland/2024/368652 Aalto University and 368653 University of Eastern Finland.
Part of the research was performed at the OtaNano Nanofab cleanroom (Micronova Nanofabrication Centre), supported by Aalto University.

\section*{Author contributions}
P.T. initiated and supervised the project. L.F. designed the sample and computed the empty-lattice approximation for the moir\'e superlattices. A.J.M. and S.E. performed simulations using the coupled-dipole approximation. S.E. fabricated the samples and conducted all experiments. E.A.M. helped with coherence measurements. All authors discussed the results and jointly wrote the manuscript.

\section*{Conflict of interest}
The authors declare no competing interests.

\clearpage

\begin{bibunit}[unsrtnat]
\input{arxiv_SI}

\renewcommand{\refname}{Supplementary References}

\putbib[refs_combined3]
\end{bibunit}
\end{document}

%% file: arxiv_SI.tex
\providecommand{\vecbold}[1]{\bm{#1}} 
\providecommand{\rvec}{\bm{r}}        
\providecommand{\kvec}{\bm{k}}        
\providecommand{\pvec}{\bm{p}}        
\providecommand{\Rvec}{\bm{R}}        
\providecommand{\Evec}{\bm{E}}        
\providecommand{\Hvec}{\bm{H}}        
\newcommand{\uv}[1]{\mathbf{\hat{#1}}}
\newcommand{\p}{\vecbold{p}}



\onehalfspacing
\setlength{\parindent}{0pt}
\setlength{\parskip}{6pt}

\setcounter{section}{0}
\setcounter{figure}{0}
\setcounter{table}{0}
\setcounter{equation}{0}

\counterwithin{figure}{section}
\renewcommand{\thefigure}{\thesection.\arabic{figure}}
\renewcommand{\thetable}{S\arabic{table}}
\renewcommand{\theequation}{S\arabic{equation}}
\renewcommand{\thesection}{S\arabic{section}}
\renewcommand{\thesubsection}{\thesection.\arabic{subsection}}

\captionsetup{font=small,labelfont=bf,labelsep=period,
              justification=justified,singlelinecheck=false}
\captionsetup[figure]{name=Supplementary Figure}
\captionsetup[table]{name=Supplementary Table}




\newcommand{\placeholder}[2][0.8\linewidth]{%
  \fbox{\parbox[c][#2][c]{#1}{\centering\color{gray}\small Insert figure here}}}
\makeatletter
\renewcommand{\numberline}[1]{\makebox[2em][l]{#1}}
\makeatother

\thispagestyle{empty}
\begin{center}
  {\Large\bfseries Supplementary Information for}\\[10pt]
  {\LARGE\bfseries Symmetry-selected coherent lasing in in-plane plasmonic moir\'e superlattices}\\[18pt]
  {\normalsize  
   Sioneh Eyvazi$^{1}$, Lukas Freter$^{1}$, Evgeny A. Mamonov$^{1}$, Antti J. Moilanen$^{2}$
   and P\"{a}ivi T\"{o}rm\"{a}$^{*}$ $^{1*}$}\\[10pt]
  {\small
   $^{1}$Department of Applied Physics, Aalto University School of Science, P.O. Box 15100, Aalto FI-00076, Finland\\
   $^{2}$Center for Photonics Sciences, University of Eastern Finland, P.O. Box 111, Joensuu FI-80100, Finland\\[6pt]
   $^{*}$Corresponding author: \href{paivi.torma@aalto.fi}{paivi.torma@aalto.fi}}
\end{center}

\vspace{1cm}
\noindent\rule{\linewidth}{0.4pt}
\vspace{-0.8cm}
\renewcommand{\contentsname}{\large Contents}
\setcounter{tocdepth}{1}
\tableofcontents
\noindent\rule{\linewidth}{0.4pt}

\Snote{Theory of commensurate moir\'e structures}
In this work, we consider 2D triangular lattices with lattice vectors
\begin{equation}
     \bm{p}_1 = p\begin{pmatrix}
        0\\1
    \end{pmatrix},\quad \vecbold{p}_2=\frac{p}{2}\begin{pmatrix}
        -\sqrt{3}\\1
    \end{pmatrix}\label{eq:lattice_vectors}
\end{equation}
and periodicity $p=|\vecbold{p}_1|=|\vecbold{p}_2|$ as parent lattices. The unit cell contains $N$ particles at positions $\rvec_\alpha$ relative to the unit-cell center.
The set of all lattice points is then given by
\begin{equation}
    \mathcal{L} = \{m\vecbold{p}_1  + n\vecbold{p}_2 + \rvec_\alpha| m,n\in\mathbb Z, \alpha=1,2,...,N\}\label{eq:lattice_original} .
\end{equation}
For future reference, we also define the Bravais lattice, which just contains the lattice sites, as
\begin{equation}
    L = \{m\vecbold{p}_1  + n\vecbold{p}_2| m,n\in\mathbb Z\}.\label{eq:L}
\end{equation}
By superposing two identical such lattices with a relative twist angle $\theta$, we obtain an in-plane moir\'e structure with lattice sites
\begin{equation}
    \mathcal{M}= \mathcal{L}^+ \cup \mathcal{L}^-,\label{eq:moire_lattice}
\end{equation}
where $\mathcal L^{\pm} = R(\pm\theta/2)\mathcal{L}$ and the rotation matrix $R$ is given by
\begin{equation}
    R(\theta) = \begin{pmatrix}
        \cos\theta&-\sin\theta\\\sin\theta&\cos\theta
    \end{pmatrix}.
\end{equation}
It can be shown that for specific angles defined by \cite{meleCommensurationInterlayerCoherence2010} (see also \cite{lopesdossantosGrapheneBilayerTwist2007,lopesdossantosContinuumModelTwisted2012,zouBandStructureTwisted2018, shallcrossQuantumInterferenceTwist2008,shallcrossElectronicStructureTurbostratic2010,scheerMagicAnglesTwisted2022} for different but equivalent formulations)
\begin{equation}
    \cos\theta_{mn} = \frac{m^2 + 4mn + n^2}{2(n^2 + mn+m^2)}\label{eq:theta}
\end{equation}
the resulting moir\'e superlattice is again a periodic lattice, where $m$ and $n$ are positive integers with greatest common divisor $1$ (i.e. they are coprime) and we restrict $m<n$ since the expression is symmetric under $m\leftrightarrow n$.
As shown in Ref.~\cite{lopesdossantosContinuumModelTwisted2012}, for a given pair $(m,n)$ the resulting moir\'e periodicity depends on whether $n-m$ is divisible by 3.
If it is not divisible by 3, the moir\'e periodicity is given by
\begin{equation}
    P_m=\vert m\vecbold{p}_1+n\vecbold{p}_2\vert = \vert n\vecbold{p}_1+m\vecbold{p}_2\vert=p\sqrt{m^2+n^2+mn}.\label{eq:Pm}
\end{equation}
If $n-m$ is divisible by 3, one can define the integers $M=(n-m)/3,\,N= (n+2m)/3$, such that $\theta_{MN}=\pi/3 -\theta_{mn}$.
Importantly, since $(m,n)$ are coprime and $n-m=3l$ for some integer $l$, it follows that $(M,N)$ are coprime and $N-M$ is not divisible by 3.
Moreover, a twist by $\pi/3-\theta$ results in an equivalent superlattice as a twist by $\theta$.
Hence, Eq.~\eqref{eq:Pm} holds for the pair $(M,N)$, and without loss of generality, we assume that $n-m$ is not divisible by 3 in the following.

In this work, for example, $(m,n)=(1,2)$ and we find
\begin{equation}
    \cos\theta = \frac{13}{14}\rightarrow \theta \approx 21.787^\circ,\quad P = \sqrt{7}p,
\end{equation}
and we drop the subscript ``$mn$'' for the twist angle from now on.
The resulting moir\'e lattice vectors shown in Fig.~1(d-f) in the main text are then given by
\begin{equation}
    \vecbold{P}_1 = \sqrt{7}p\begin{pmatrix}
        -1\\0
    \end{pmatrix},\quad \vecbold{P}_2 = R(2\pi/3)\vecbold{P}_1=\sqrt{7}p\begin{pmatrix}
        \frac{1}{2}\\ \frac{-\sqrt{3}}{2}
    \end{pmatrix}.
\end{equation}

In particular, we consider honeycomb and kagome lattices as parent lattices, as shown in Figs.~1(b),(c) in the main text, with particle positions
\begin{equation}
    \vecbold{r}_1=\begin{pmatrix}
        0\\0
    \end{pmatrix},\quad\vecbold{r}_2=\begin{pmatrix}
        \frac{p}{\sqrt{3}}\\0
    \end{pmatrix}\quad\text{(Honeycomb)}
\end{equation}
and
\begin{equation}
\begin{split}
    \vecbold{r}_1=\begin{pmatrix}
        0\\0
    \end{pmatrix},\quad\vecbold{r}_2=\begin{pmatrix}
        0\\\frac{p}{2}
    \end{pmatrix},\quad \vecbold{r}_3=\frac{p}{4}\begin{pmatrix}
        -\sqrt{3}\\1
    \end{pmatrix}
    \end{split}\quad\text{(Kagome)}.
\end{equation}

\begin{figure}
    \centering
    \includegraphics[width=0.4\linewidth]{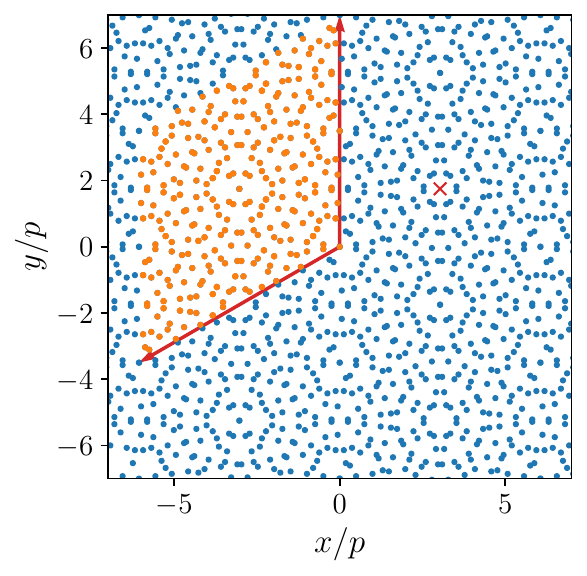}
    \caption{Example of a Kagome moir\'e lattice that is $C_2$ symmetric around the origin, but $C_6$ symmetric with respect to the point indicated with the red cross. The unit cell is marked in orange, and the moir\'e lattice vectors in red. The twist angle is $\theta=16.43^\circ$, corresponding to $(m,n)=(3,5)$.}
    \label{fig:kg_moire_c6_shift}
\end{figure}

\noindent\textbf{Symmetries}\\
Depending on the axis of rotation, the honeycomb and Kagome lattices can have $C_2, C_3$, or $C_6$ rotational symmetry. 
This is indicated by the purple ellipse, green triangle, and red hexagon in Fig.~1(b,c) in the main text.
When twisting two layers of the same lattice to create a moir\'e structure, the symmetry of the resulting superlattice depends, in general, on the origin of rotation, which we call $\vecbold{c}$.
To see this, consider the moir\'e lattice $\mathcal{M}=\mathcal{L}\cup\mathcal{L}_{\theta,\vecbold{c}}$ made up of the unrotated lattice given in Eq.~\eqref{eq:lattice_original} and the rotated lattice $\mathcal{L}_{\theta,\vecbold{c}}=R_{\vecbold{c}}(\theta)\mathcal{L}$,
where $R_{\vecbold{c}}(\theta)=T_{\vecbold{c}} R(\theta)T^{-1}_{\vecbold{c}}$ parametrizes a rotation of angle $\theta$ about the point $\vecbold{c}$,
and $T_{\vecbold{c}}$ is a translation by $\vecbold{c}$. 
It is easily shown that $\mathcal{L_{\theta,\vecbold{c}}} = R(\theta)\mathcal{L} + (1-R(\theta))\vecbold{c}$.
We assume that the unrotated lattice has $C_n$ symmetry with respect to the origin, i.e., $R(2\pi/n)\mathcal{L} = \mathcal{L}$.
To check if the moir\'e lattice has $C_n$ symmetry, we simply compute
\begin{align}
    R(2\pi/n)\mathcal{M} &= R(2\pi/n)\mathcal{L}\cup R(2\pi/n)\mathcal{L}_{\theta,\vecbold{c}}\\
    &= \mathcal{L}\cup (R(\theta)\mathcal{L} + R(2\pi/n)(1-R(\theta))\vecbold{c}),
\end{align}
which is in general not the same as $\mathcal{M}$.
In other words, if the parent lattices have $C_n$ symmetry with respect to the origin and the twist is with respect to the origin, then the moir\'e structure is guaranteed to be $C_n$ symmetric as well. A rotation about a different axis, however, will in general break the $C_n$ symmetry \emph{with respect to the origin}. It might well be that there is another point with respect to which the lattice has some rotational symmetry.
In Fig.~\ref{fig:kg_moire_c6_shift}, a kagome moir\'e lattice with a twist angle of $\theta=16.43^\circ$ rotated about the purple ellipse in Fig.~1(c) of the main text is shown. As expected, the resulting lattice has only $C_2$ symmetry with respect to the origin. However, it has $C_6$ symmetry with respect to a different point indicated by a red cross.
For the twist angle $\theta=21.787^\circ$ used in this work, however, this does not happen, as can be seen from Fig.~1(d-f) in the main text.\\

\noindent\textbf{Empty lattice approximation and structure factor}\\
The band structure of a plasmonic lattice can be calculated using the empty lattice approximation (ELA), which assumes that each lattice site is an infinitely weak perturbation to the light field. The empty lattice dispersion, i.e., the mode energy as a function of in-plane wave vector $\kvec_\parallel=(k_x,k_y)$, is given by
\begin{equation}
    \hslash\omega_{ij} = \frac{\hslash c}{n}\vert\vert \kvec_\parallel +i\vecbold{b}_1+j\vecbold{b}_2\vert\vert
\end{equation}
where $\vecbold{b}_1,\vecbold{b}_2$ are the reciprocal lattice vectors defined by $\vecbold{p}_i\cdot\vecbold{b}_j=2\pi\delta_{ij}$ and $n$ is the refractive index of the host material.
In the case of a triangular lattice from Eq.~\eqref{eq:lattice_vectors}, the reciprocal basis is
\begin{equation}
    \vecbold{b}_1 =\frac{2\pi}{p} \begin{pmatrix}
        1/\sqrt{3}\\1
    \end{pmatrix},\quad \vecbold{b}_2 = \frac{2\pi}{p}\begin{pmatrix}
        -2/\sqrt{3}\\0
    \end{pmatrix}.
\end{equation}
Analogous to Eq.~\eqref{eq:L}, we define the reciprocal lattice as the set
\begin{equation}
    L^\ast = \{m\vecbold{b}_1+n\vecbold{b}_2| m,n \in\mathbb Z\}.\label{eq:Lstar}
\end{equation}
The strength of a given mode $(i,j)$ at a reciprocal lattice site $\kvec_{ij} = i\vecbold{b}_1+j\vecbold{b}_2\in L^\ast$ depends on the structure factor~\cite{egamiBraggPeaksStructural2003, vaskinLightemittingMetasurfaces2019}
\begin{equation}
    S(\kvec_{ij}) = \frac{1}{N^2}\left\vert \sum_{\alpha=1}^{N}\ee^{\im\kvec_{ij}\cdot\rvec_\alpha}\right\vert^2,\label{eq:S}
\end{equation}
where $N$ is the number of particles per unit cell and $\rvec_\alpha$ are the particle positions inside a unit cell. 
The structure factor is between $0$ and $1$, and describes how the scattered intensity depends on the interference of the scattered light from the individual particles in the unit cell.
For a commensurate moir\'e structure, the resulting superlattice will again be a triangular lattice with larger lattice vectors $\vecbold{P}_1, \vecbold{P}_2$ and $N_m$ particles per unit cell. 
We denote the corresponding reciprocal moir\'e lattice vectors by $\vecbold{G}_1$ and $\vecbold{G}_2$.
In terms of the empty lattice theory, this means that the resulting reciprocal space is also a triangular lattice, but with a smaller Brillouin zone.
Similar to Eqs.~\eqref{eq:L} and \eqref{eq:Lstar}, we denote the Bravais lattice sites and the reciprocal lattice sites of the moir\'e lattice by $\Lambda$ and $\Lambda^\ast$, respectively.
Moreover, the real and reciprocal lattice sites of the twisted parent layers are denoted as $L_\pm=R(\pm\theta/2)L$ and $L_\pm^\ast=R(\pm\theta/2)L^\ast$, respectively.

Then, for a given reciprocal moir\'e lattice site $\vecbold{K}_{ij} = i\vecbold{G}_1 + j\vecbold{G}_2\in \Lambda^\ast$, we can distinguish two cases:
\begin{enumerate}
    \item $\vecbold{K}_{ij}\in L_+^\ast$ and/or $\vecbold{K}_{ij}\in L_-^\ast$, i.e. $\vecbold{K}_{ij}$ is also a reciprocal lattice site of either one or both of the parent lattices. We call $\vecbold{K}_{ij}$ a ``parent mode''.
    \item $\vecbold{K}_{ij}\notin L_+^\ast$ and $\vecbold{K}_{ij}\notin L_-^\ast$, i.e. $\vecbold{K}_{ij}$ is a pure moir\'e lattice site. We call $\vecbold{K}_{ij}$ a ``moir\'e mode''.
\end{enumerate}

The structure factor for parent modes is generally orders of magnitude larger than the structure factor of moir\'e modes.
To show this, we consider for simplicity a moir\'e structure with one particle per unit cell in the parent lattices, $\rvec_1=(0,0)^T$.
We can group the $N_m$ moir\'e unit cell particles into two sets: the first set (second set) contains the particles from $\mathcal{L}^+$ ($\mathcal{L}^-)$ denoted by $\rvec_\alpha^+$ ($\rvec_\alpha^-$), and both sets are of size $d$.
Note that the two sets can have shared elements, i.e., particles that belong to both parent lattices, such that $d$ need not be equal to $N_m/2$.
The sum in the structure factor in Eq.~\eqref{eq:S} then splits into three parts
\begin{equation}
    \sum_{\alpha=1}^{N_m}\ee^{\im\vecbold{K}_{ij}\cdot\rvec_\alpha} = \underbrace{\sum_{\alpha=1}^{d}\ee^{\im \vecbold{K}_{ij}\cdot\rvec_\alpha^+}}_{A_+}+\underbrace{\sum_{\alpha=1}^{d}\ee^{\im \vecbold{K}_{ij}\cdot\rvec_\alpha^-}}_{A_-}-F,\label{eq:ApAm}
\end{equation}
where $A_\pm$ are the sums running over the sets $\rvec_\alpha^\pm$, and $F$ is a correction term that takes care of double counting if there are shared particles between $\rvec_\alpha^+$ and $\rvec_\alpha^-$.
Let us now assume case 1, and for concreteness let $\vecbold{K}_{ij} \in L_+^\ast$. By definition, $\ee^{\im\vecbold{K}_{ij}\cdot \rvec_\alpha^+}=1$ such that $A_+ = d$. The same argument holds for $A_-$ if $\vecbold{K}_{ij} \in L_-^\ast$.
For case 2, $\vecbold{K}_{ij}\notin L_+^\ast$ and $\vecbold{K}_{ij}\notin L_-^\ast$, and we focus on $A_+$ (again, the same argument holds for $A_-$).
We then choose some lattice site $\vecbold{x}\in L_+$ with $\exp(\im\vecbold{K}_{ij}\cdot\vecbold{x})\neq 1$ and notice that
\begin{equation}
    A_+\ee^{\im\vecbold{K}_{ij}\cdot\vecbold{x}} = \sum_{\alpha=1}^{d} \ee^{\im\vecbold{K}_{ij}\cdot (\rvec_\alpha^++\vecbold{x})} = \sum_{\alpha=1}^{d} \ee^{\im\vecbold{K}_{ij}\cdot (\rvec_\alpha^++\vecbold{x}+\vecbold{t}_\alpha)} = \sum_{\alpha=1}^{d} \ee^{\im\vecbold{K}_{ij}\cdot \tilde\rvec_\alpha^+} = A_+.\label{eq:Aplus}
\end{equation}
In the second equality, we added a lattice vector $\vecbold{t}_\alpha \in \Lambda$, which does not change anything because, by definition, $\vecbold{K}_{ij}\cdot \vecbold{t}_\alpha=2\pi l, l\in\mathbb Z$, and in the third equality we used the fact that we can choose $\vecbold{t}_\alpha$ to move $\rvec_\alpha^+ +\vecbold{x}+\vecbold{t}_\alpha$ back into the moir\'e unit cell, i.e. $\rvec_\alpha^+ +\vecbold{x}+\vecbold{t}_\alpha=\Tilde{\rvec}_\alpha^+$. This last step generally permutes the unit cell particles, but since we sum over all particles $\tilde\rvec_\alpha^+$, we can relabel $\tilde\rvec_\alpha^+\rightarrow \rvec_\alpha^+$ and recover $A_+$.
From Eq.~\eqref{eq:Aplus}, it is clear that $A_+=0$, since we assumed $\exp(\im\vecbold{K}_{ij}\cdot\vecbold{x})\neq 1$.
To summarize: if $\vecbold{K}_{ij}$ belongs to the reciprocal lattice of the parent lattice $L_\pm^\ast$, then $A_\pm = d$, otherwise $A_\pm = 0$.

\begin{figure}
    \centering
    \includegraphics[width=0.7\linewidth]{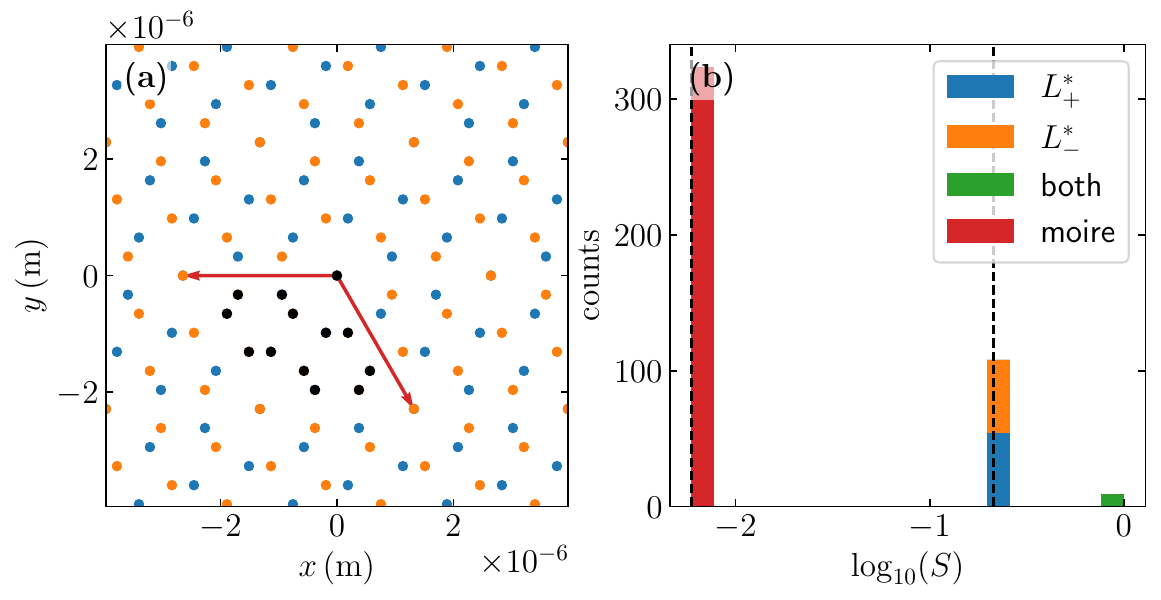}
    \caption{Structure factor scaling in a moir\'e lattice. (a) Real-space lattice of a simple triangular moir\'e lattice with one particle per unit cell in the parent lattices, and twist angle $21.787^\circ$. Blue and orange indicate that the particles belong to the first or second parent lattice, and the moir\'e unit cell particles are marked in black. Red arrows mark the moir\'e lattice vectors. (b) Histogram for the structure factor of the modes at reciprocal lattice sites $\vecbold{K}_{ij}$ with $-10\leq i,j\leq 10$. The black dashed lines are at $\log_{10}(1/13^2)\approx-2.23$ and at $\log_{10}(6^2/13^2)\approx -0.67$.}
    \label{fig:structure_hex}
\end{figure}

Let us now explicitly look at a moir\'e structure with one particle per unit cell in the parent lattices with a twist angle of $\theta=21.787^\circ$ (see Fig.~\ref{fig:structure_hex}(a)).
The moir\'e unit cell has $N_m=13$ particles (marked in black), and the two parent lattices have one shared particle at the origin. 
This means that $d=7$, i.e. each parent lattice contributes 7 particles to the moir\'e unit cell, and the particle at the origin is shared.
For a parent mode of the lattice $L_+$, which is not simultaneously a parent mode of lattice $L_-$, we know that $A_+ = d$ and $A_-=0$. However, we have counted the particle at the origin twice, which is why we need to subtract $F=1$ (c.f.~\eqref{eq:ApAm}) to obtain  
\begin{equation}
    S(\vecbold{K}_{ij}) = \frac{|7 + 0 - 1|^2}{13^2} \approx 0.213\quad \vecbold{K}_{ij}\in L^\ast_+\text{ and }\vecbold{K}_{ij}\notin L_-^\ast.
\end{equation}
By symmetry, the same holds if we look at a parent mode of the lattice $L_-$ which is not a parent mode of the lattice $L_+$. A summary of all cases is presented in Table~\ref{tab:S}, and a numerical verification is shown in Fig.~\ref{fig:structure_hex}(b). Importantly, the structure factor for moir\'e modes is equal to $1/N_m^2$, which is much smaller than the structure factor of the parent modes.

\begin{table}
    \centering
    \begin{tabular}{|c|c|c|c|}
    \hline
        $\vecbold{K}_{ij}$ &$A_+$  &$A_-$  & $S(\vecbold{K}_{ij})$\\ \hline
         $\in L_+^\ast$ and $\in L_-^\ast$& 7 & 7 & $(7+7-1)^2/13^2=1$\\
         $\in L_+^\ast$ and $\notin L_-^\ast$& 7 & 0 & $(7+0-1)^2/13^2=0.213$\\
         $\notin L_+^\ast$ and $\notin L_-^\ast$& 0 & 0 & $(0+0-1)^2/13^2=0.0059$\\ \hline
    \end{tabular}
    \caption{Summary of structure factor values for the moir\'e lattice from Fig.~\ref{fig:structure_hex}(a) depending on whether the reciprocal moir\'e lattice site is a parent mode for both parent lattices, a parent mode for one parent lattice, or a pure moir\'e mode. }
    \label{tab:S}
\end{table}

\begin{figure}
    \centering
    \includegraphics[width=1\linewidth]{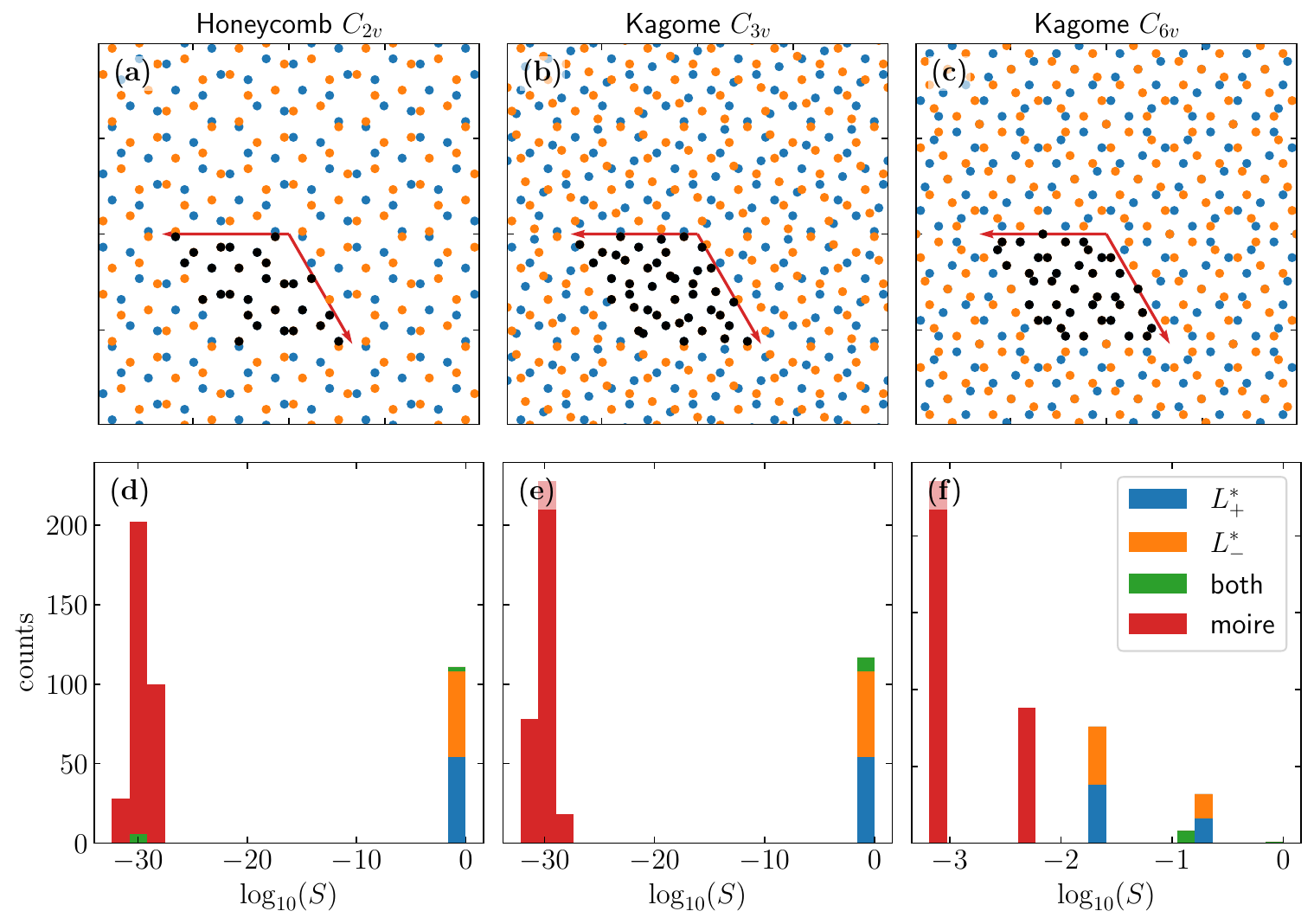}
    \caption{Structure factor for the three moir\'e lattices studied in this work. (a-c) Real-space lattice of a $C_{2v}$ honeycomb, $C_{3v}$ kagome and $C_{6v}$ kagome moir\'e lattice with a twist angle of $21.787^\circ$. Blue and orange dots indicate particles belonging to the first or second parent lattice, and black marks the moir\'e unit-cell particles. Red arrows mark the moir\'e lattice vectors. (d-f) Histogram for the structure factor of the modes at reciprocal lattice sites $\vecbold{K}_{ij}$ with $-10\leq i,j\leq 10$. 
    Note that the structure factor of the moir\'e modes for the $C_{2v}$ honeycomb and the $C_{3v}$ kagome lattice are practically zero, whereas for the $C_{6v}$ kagome lattice they retain finite values. This can be traced back to the fact that the $C_{2v}$ honeycomb and the $C_{3v}$ kagome lattices have no overlapping particles in the moir\'e unit cell, and the $C_{6v}$ kagome lattice has two overlapping particles per unit cell.}
    \label{fig:structure_all}
\end{figure}

If the parent lattices have more than one particle per unit cell, the above analysis becomes more complicated. For honeycomb and kagome parent lattices, however, the parent modes are still generally stronger than the moir\'e modes, which we show numerically in Fig.~\ref{fig:structure_all}. 
We also see that the $C_{2v}$ honeycomb and the $C_{3v}$ kagome moir\'e lattices have moir\'e modes with a structure factor of practically zero, which can be traced back to the fact that these lattices do not have shared particles from the parent lattices. 
In contrast, the $C_{6v}$ kagome lattice has two shared particles per unit cell.

\noindent\textbf{Structural Fourier spectrum of the moir\'e superlattices}\\
\begin{figure}[!htbp]
  \centering
  \includegraphics[width=16cm]{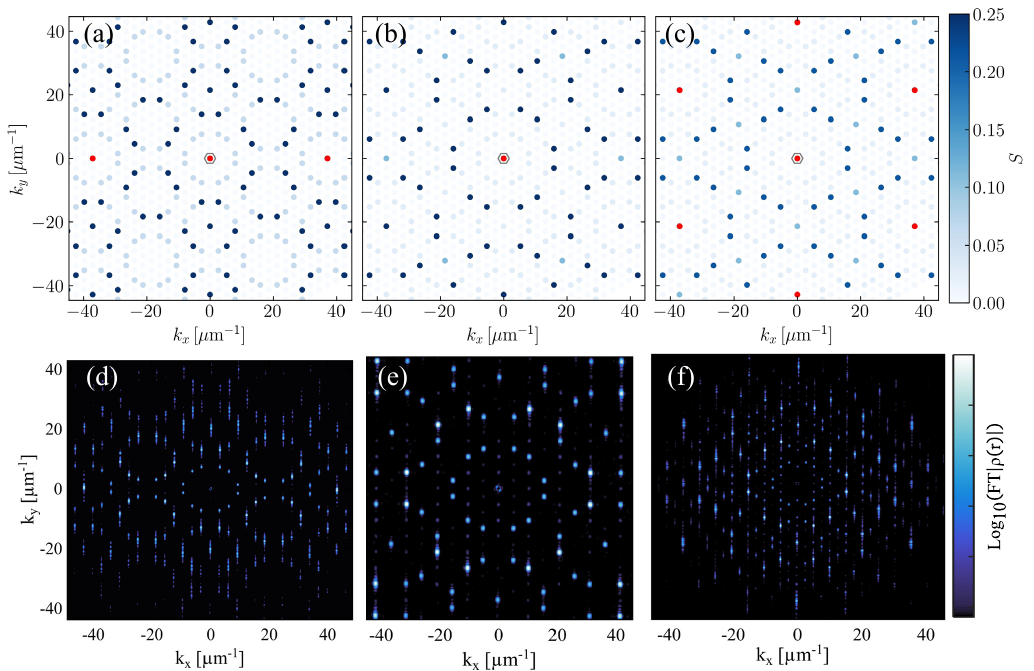}
  \caption{ Reciprocal lattice with lattice points weighted by the structure factor $S$ (a-c) and two-dimensional Fourier transform of the corresponding SEM images of fabricated samples (d–f) are presented ($\mathcal{F}\{|\rho(\mathbf{r})|^2\}$, where $\rho$ is the particle distribution).
  In the numerical calculations in panels (a-c), the red dots mark reciprocal lattice sites with $S=1$, and the hexagon in the center shows the Brillouin zone.
  Panels (a) and (d) display the Fourier spectrum of the $C_{2v}$-symmetric honeycomb lattice, (b) and (e) show the $C_{3v}$-symmetric kagome lattice, and (c) and (f) show the $C_{6v}$-symmetric kagome moiré superlattices for the designed and SEM images, respectively. Note that the reciprocal-space components are associated with the underlying periodicities and spatial arrangement of the moir\'e superlattice.}
  \label{fig:FFT2}
\end{figure}
Taking the Fourier transform of the real-space moir\'e lattice gives the reciprocal lattice, with lattice sites weighted by the structure factor.
We demonstrate this by taking the Fourier transform of SEM images of our moir\'e lattices.
Figures~\ref{fig:FFT2}(a)-(c) show the reciprocal lattice of the $C_{2v}$ honeycomb, the $C_{3v}$ kagome, and the $C_{6v}$ kagome moir\'e structures.
The color indicates the structure factor $S(\vecbold{K}_{ij})$ of the reciprocal lattice site $\vecbold{K}_{ij}=i\vecbold{G}_1+j\vecbold{G}_2$ (c.f. Eq.~\ref{eq:S}).
The red-marked lattice sites have a structure factor of $S=1$, and the small hexagon in the center marks the Brillouin zone.
Figures~\ref{fig:FFT2}(d)-(f) show the Fourier transform of the measured SEM image of the particle distribution.

\Snote{Lasing in honeycomb parent lattice with ELA modes}
\begin{figure}[!htbp]
  \centering
  \includegraphics[width=17cm]{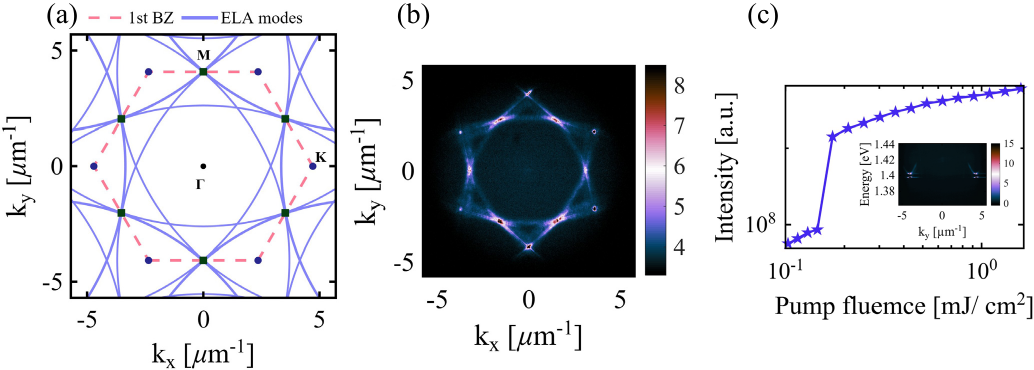}
  \caption{Lasing modes in a single honeycomb lattice with a nearest-neighbor particle spacing of 514~nm. (a) The ELA modes calculated for the parent honeycomb lattice at an energy of 1.4~eV. The first Brillouin zone of the honeycomb lattice is indicated by a pink dashed outline, with the corresponding high-symmetry points labeled. (b) $k$-space distribution of the lasing emission collected from the sample at a pump fluence of $0.302~\mathrm{mJ/cm^2}$. (c) Dependence of the lasing peak intensity on pump fluence. The inset presents the energy spectrum measured along $k_y$ at a pump fluence of $0.302~\mathrm{mJ/cm^2}$.}
  \label{fig:parent}
\end{figure}


\Snote{\texorpdfstring{$C_{2v}$}{C2v}-symmetric kagome in-plane moir\'e superlattice }

\begin{figure}[!htbp]
  \centering
  \includegraphics[width=16cm]{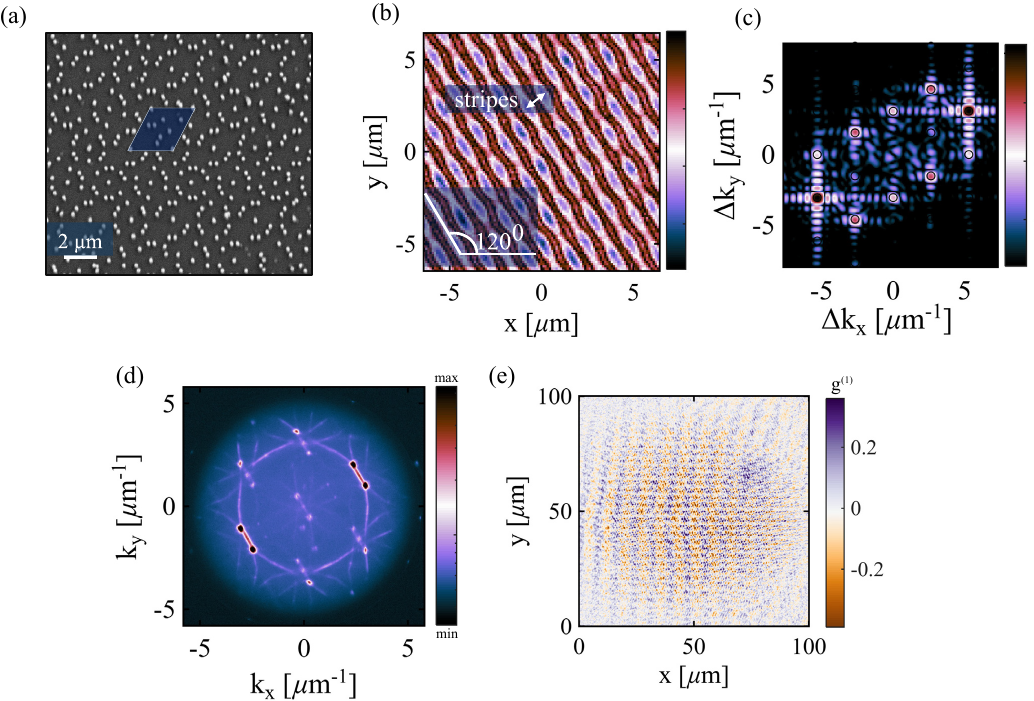}
  \caption{$C_{2v}$-symmetric kagome in-plane moir\'e superlattice. (a) SEM image of $C_{2v}$-symmetric kagome moir\'e lattice with unit cell marked. (b) Lasing emission image in real space. The colorbar is on the log scale. (c) and (d) show the $\log \mathrm{FFT}$ of the real-space and the direct k-space lasing distribution, at the pump fluence of $1.25~\mathrm{mJ/cm^2}$, respectively. (e) Real-space interference emission at a pump fluence of $0.404~\mathrm{mJ/cm^2}$ measured by a folded Michelson interferometer. }
  \label{fig:KG_C2}
\end{figure}
The SEM image shown in panel (a) displays the mirror symmetries along $30^\circ$ and $120^\circ$. The real-space image in panel (b) exhibits linear interference fringes oriented along $120^\circ$. The corresponding far-field 2D Fourier-space image (obtained either experimentally or via Fourier transform of the real-space data; see Fig.~\ref{fig:FFT}) displays a single dominant peak along $30^\circ$, with the peak separation equal to $2G_m$. Analogous to $C_{2v}$-symmetric honeycomb moir\'e lattices, lasing is observed at the T points. Interference between the T-point modes produces fringes oriented at $120^\circ$ with a spatial period of $1.026~\mu\text{m}$. Polarization-resolved emission measurements reveal pronounced T-point lasing for horizontal and vertical analyzer orientations, whereas emission for analyzer axes tilted by approximately $30^\circ$–$45^\circ$ is suppressed, and other modes dominate the lasing response. Real-space imaging of the transmitted emission for each polarization state further indicates spatially coherent emission, manifested as well-defined fringe patterns.

\Snote{ELA modes and lasing emission of the \texorpdfstring{$C_{2v}$}{C2v}-symmetric honeycomb moir\'e lattice with and without a vertically oriented polarizer }

\begin{figure}[!htbp]
  \centering
  \includegraphics[width=16cm]{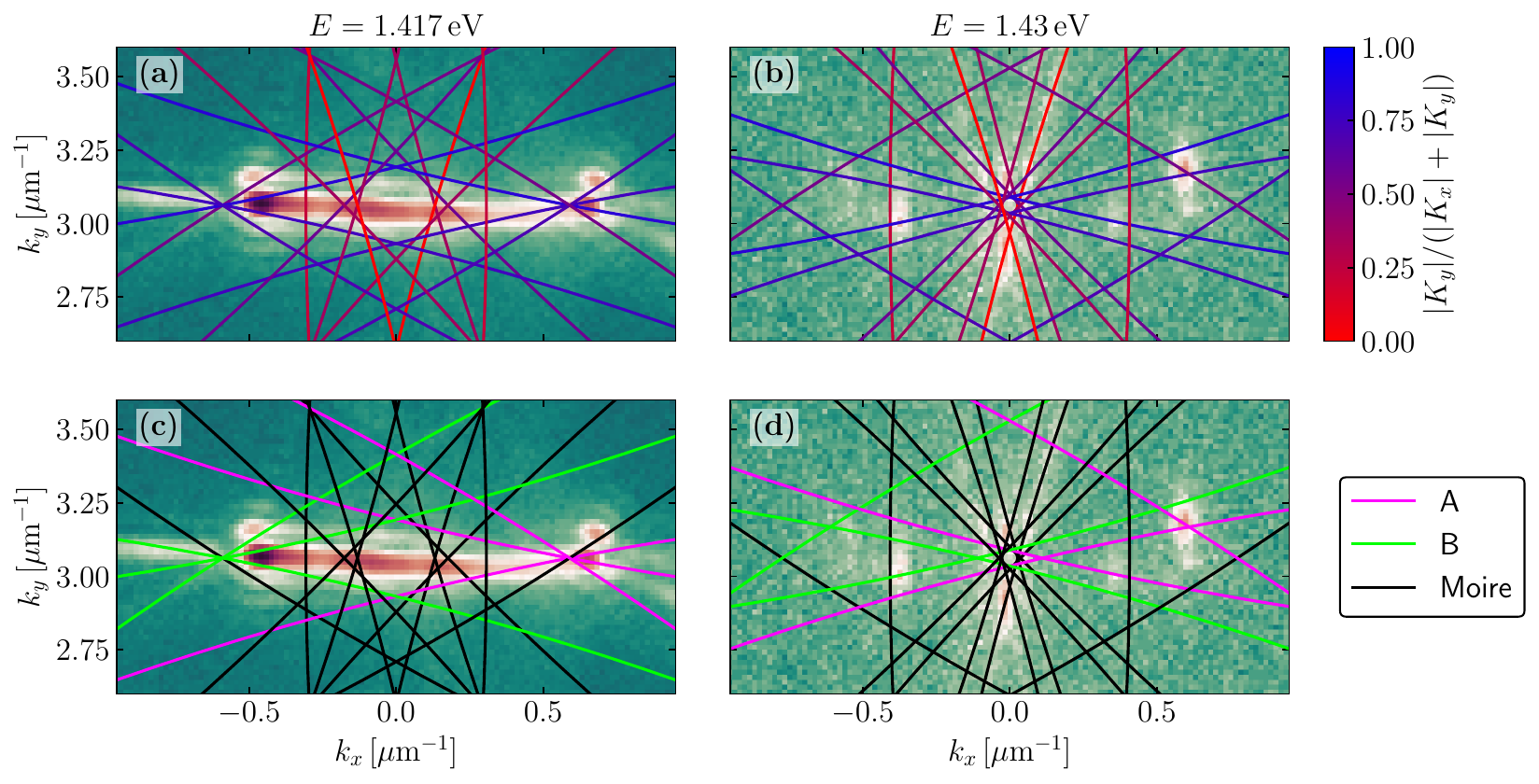}
  \caption{Lasing emission in k-space with overlaid ELA modes. (a), (b) Total emission and emission after passing through a vertically oriented polarizer, with ELA modes calculated at $E=1.417\,\mathrm{eV}$ and $E=1.43\,\mathrm{eV}$, respectively. The color code for the ELA modes indicates the linear polarization character, as discussed in Ref.~\cite{lehikoinenFlatBandsDiffraction2026}. (c), (d) Same as (a) and (b), but the ELA modes are color-coded according to whether they belong to parent lattice A or B, or if they are pure moir\'e modes.}
  \label{fig:sup_hc_c2}
\end{figure}

Figure~\ref{fig:sup_hc_c2}(a) shows the total lasing emission with overlaid ELA modes at 1.417~eV. 
The ELA modes are colored based on their TE/TM character, where $K_{x,y}$ are the $x$ and $y$ components of the reciprocal lattice site of the corresponding mode.
Since the total emission is dominated by horizontal polarization, Fig.~\ref{fig:sup_hc_c2}(b) shows the lasing emission after passing through a vertically oriented polarizer.
The vertically polarized emission is at approximately 1.43~eV, and the ELA modes show that there are many mode crossings close to the $\Gamma_m$ point.
Panels (c) and (d) show the same data as panels (a) and (b), but the color code for the ELA modes shows whether they belong to the sublattice A or B, or if they are pure moir\'e modes.


\Snote{\texorpdfstring{$C_{3v}$}{C3v} and \texorpdfstring{$C_{6v}$}{C6v}-symmetric honeycomb in-plane moir\'e superlattices}

\begin{figure}[!htbp]
  \centering
  \includegraphics[width=16cm]{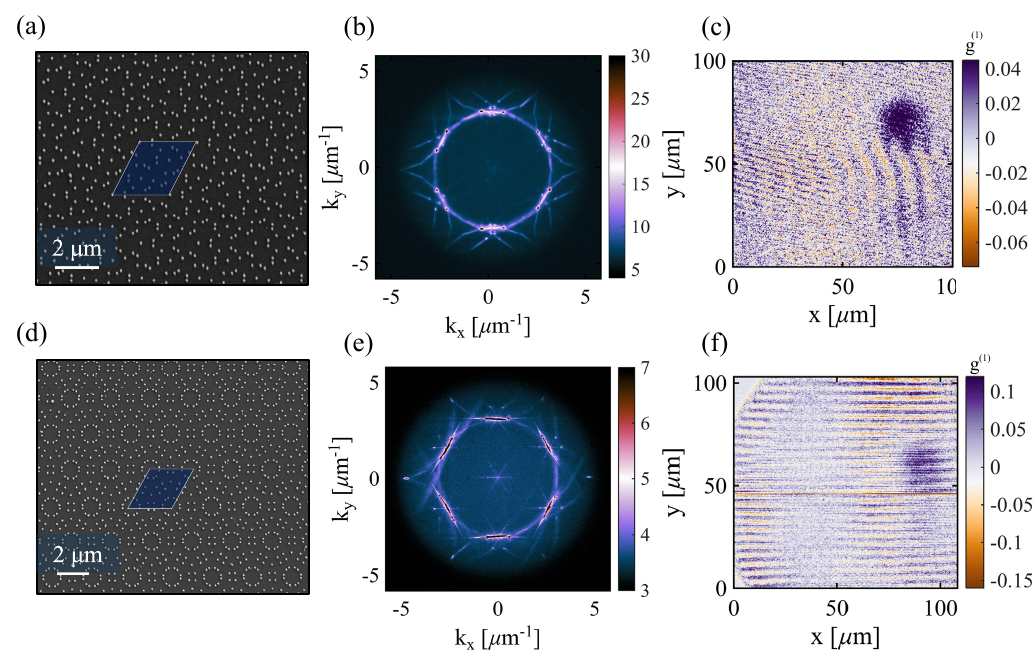}
  \caption{$C_{3v}$ and $C_{6v}$-symmetric honeycomb in-plane moir\'e superlattices. The SEM images of (a) $C_{3v}$ and (d) $C_{6v}$-symmetric honeycomb moir\'e lattices with their corresponding unit cell. Lasing emission image in k-space and spatial-coherence measurements in real space are plotted in (b), (c) for $C_{3v}$ and (e), (f) for $C_{6v}$-symmetric lattices, respectively. The lasing emission image in k-space is measured at the pump fluences of $0.29~\mathrm{mJ/cm^2}$ for $C_{3v}$ and $0.73~\mathrm{mJ/cm^2}$ for $C_{6v}$-symmetric lattices. The pump fluence for the interference pattern is $0.3~\mathrm{mJ/cm^2}$}.
  \label{fig:C3_C6_HC}
\end{figure}

\Snote{Lasing emission in real-space of \texorpdfstring{$C_{2v}$}{C2v}, \texorpdfstring{$C_{3v}$}{C3v} and \texorpdfstring{$C_{6v}$}{C6v}-symmetric honeycomb and kagome moir\'e superlattices with corresponding Fourier transform of each real-space image}
\begin{figure}[!htbp]
  \centering
  \includegraphics[width=16cm]{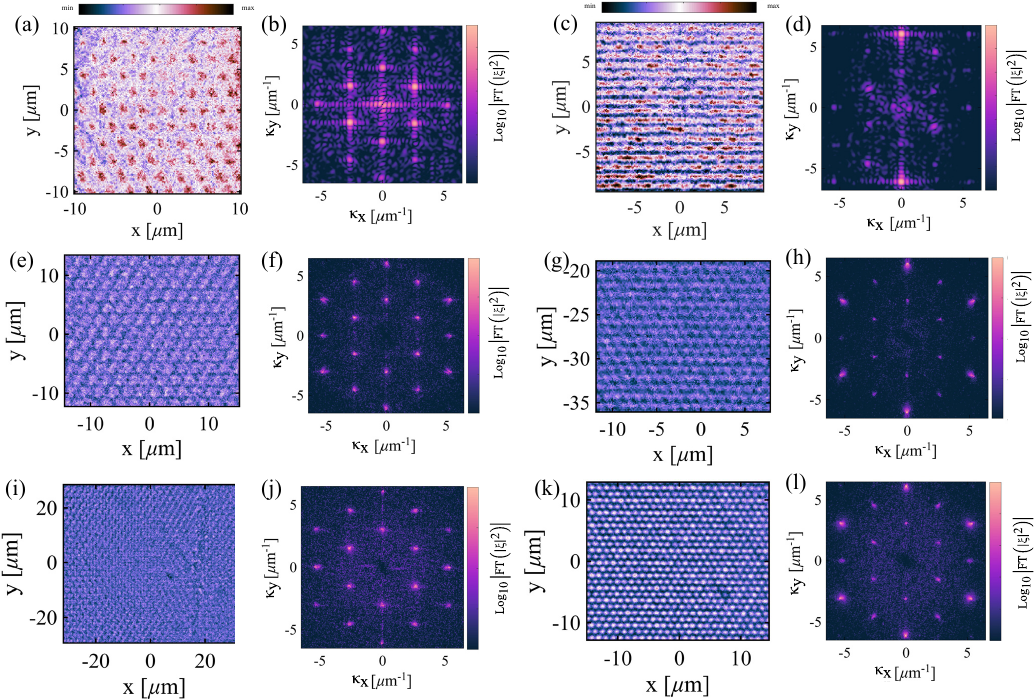}
  \caption{(a) and (c) show real-space lasing emission under vertical and horizontal polarization for a honeycomb $C_{2v}$-symmetric moir\'e lattice, respectively. (b) and (d) show the Fourier transform of lasing emission in real space of the corresponding real-space images in panels (a) and (c), respectively. (e) and (g) show the real-space lasing emission image of honeycomb $C_{3v}$- and $C_{6v}$-symmetric lattices, respectively. (f) and (h) are the Fourier transforms of the corresponding real-space images of panels (e) and (g). (i) and (k) show lasing emission in real space of kagome $ C _ {3v} $- and $C_{6v}$-symmetric lattices, respectively. (j) and (l) are the Fourier transforms of the corresponding real-space images of panels (i) and (k). The Fourier transform of the real-space emission intensity, $|\mathcal{F}{\{|\xi(\mathbf{r})|^2\} }|$, reveals the spatial frequencies of the intensity modulations. On the other hand, the measured momentum-space emission provided experimentally corresponds to  $|\mathcal{F}{\{\xi(\mathbf{r})\}}|^2$, and reveals the emitting momentum states.
  Note that the positions of the Fourier peaks are measured relative to the central zero-frequency component and compared with the momentum separations between the lasing modes observed in $k$-space. For example, the Fourier peaks at $\kappa_y\approx\pm6.12,\mu\mathrm{m}^{-1}$ in panel (d) correspond to the momentum separation $\Delta k_y\approx6.12\mu\mathrm{m}^{-1}$ between the two lasing components at $k_y\approx\pm3.06\mu\mathrm{m}^{-1}$ in Fig.~2(g). This is because the intensity $|\xi|^2$ contains the sum- and difference frequencies of the frequencies in the amplitude $\xi$: If $\xi(x)=\cos(k_1x)+\cos(k_2x)$ containing frequencies $k_1, k_2$, then $|\xi(x)|^2$ contains the frequencies $2k_1, 2k_2, k_1+k_2$ and $|k_2-k_1|$.}
  \label{fig:FFT} 
\end{figure}

\Snote{Evolution of lasing emission in k-space with varied periodicity for kagome moiré superlattices at a 21.787\texorpdfstring{$^\circ$}{\textdegree} twist angle under different symmetry conditions}

\begin{figure}[!htbp]
  \centering
  \includegraphics[width=13cm]{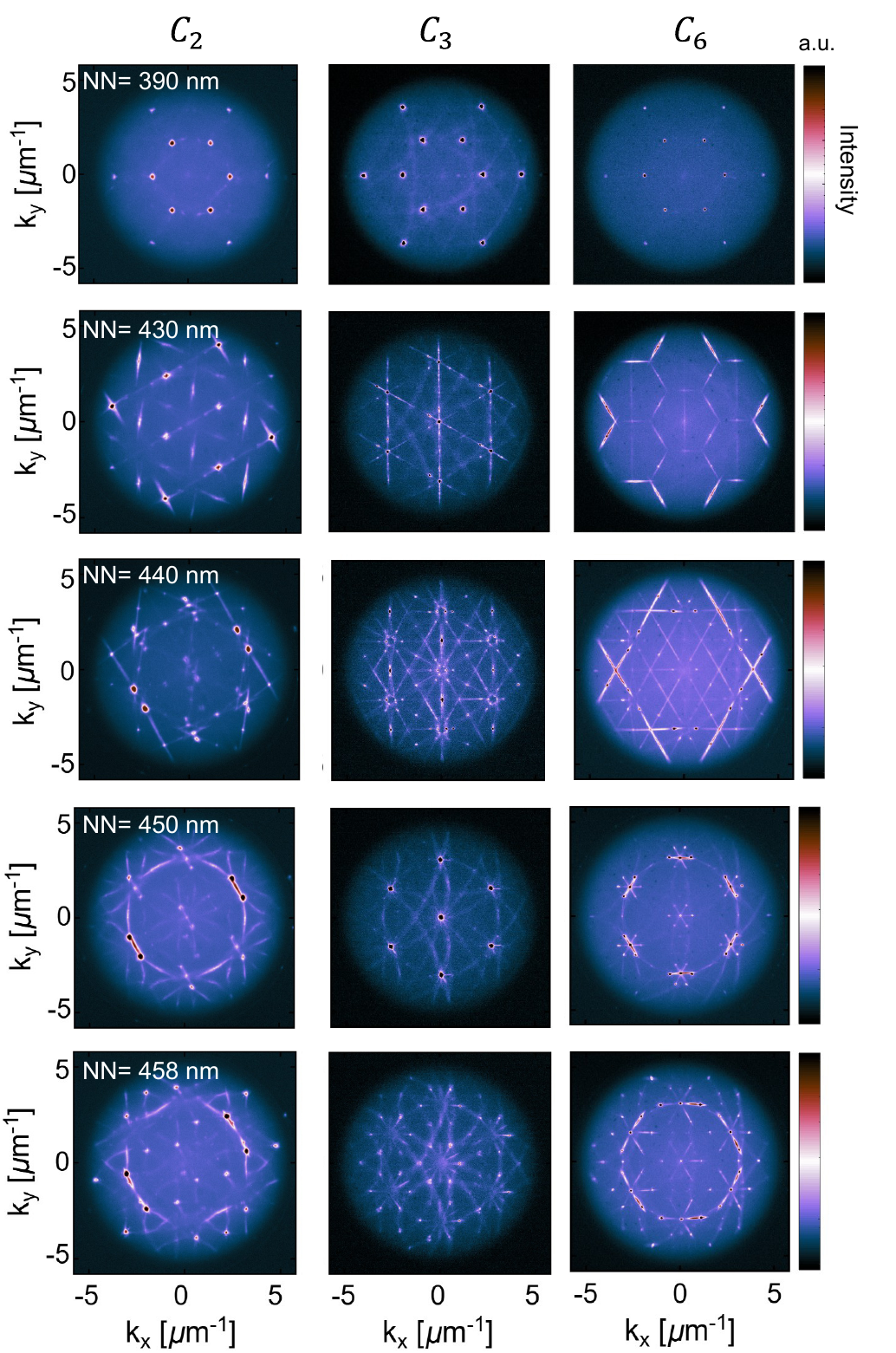}
  \caption{Evolution of lasing emission in k-space with varied periodicity for kagome moiré superlattices at a 21.787\texorpdfstring{$^\circ$}{\textdegree} twist angle under different symmetry conditions. The nearest neighbor spacings (NN) between parent particles are written on the images.}
  \label{fig:KG_period}
\end{figure}
\begin{figure}[H]
  \ContinuedFloat          
  \centering
  \includegraphics[width=13cm]{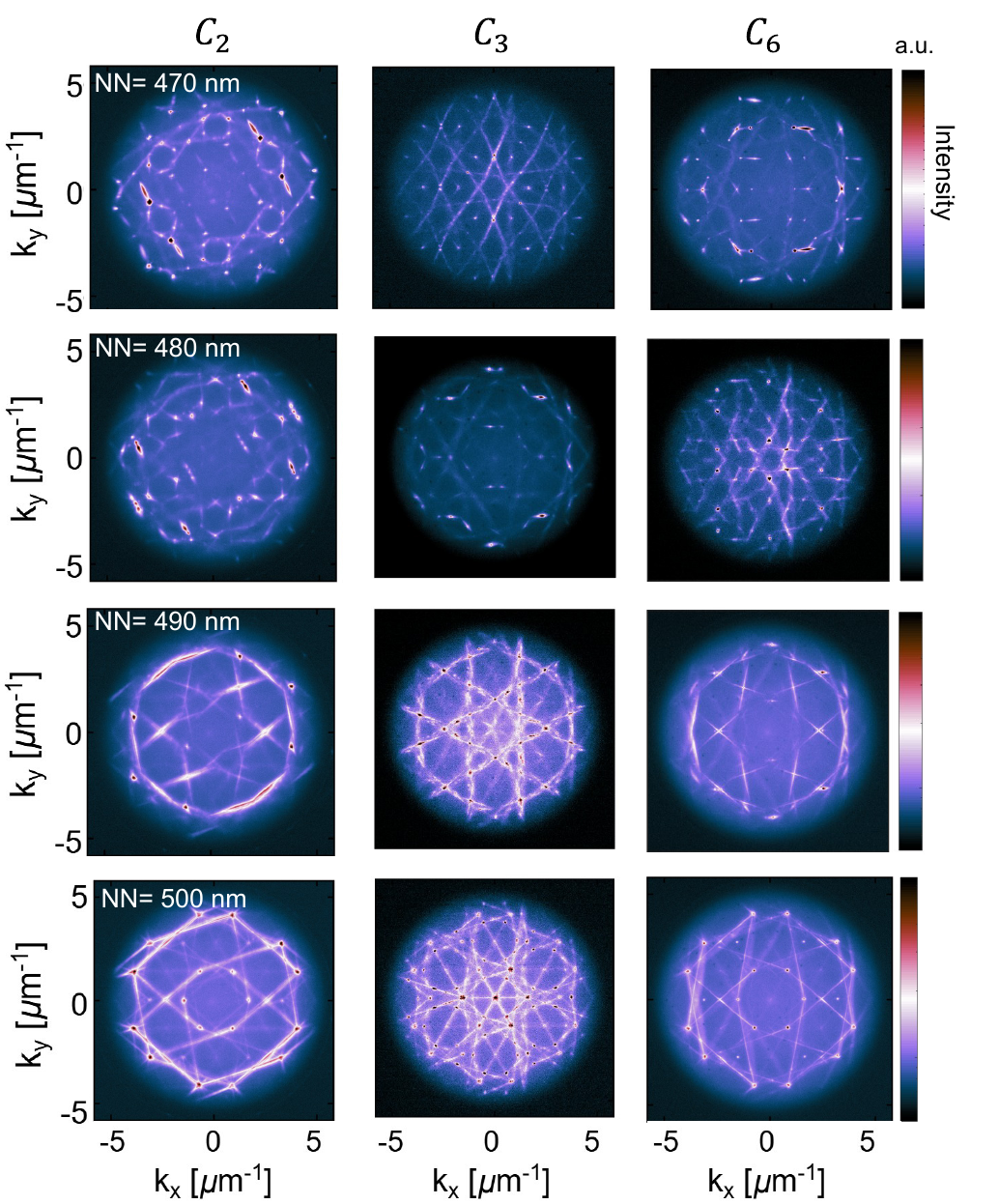}
  \caption{Evolution of lasing emission in k-space with varied periodicity for kagome moiré superlattices at a 21.787$^\circ$ twist angle under different symmetry conditions. The nearest neighbor spacings (NN) between parent particles are written on the images.}
\end{figure}

\Snote{Evolution of lasing emission in k-space with varied periodicity for  honeycomb moiré superlattices at a 21.787\texorpdfstring{$^\circ$}{\textdegree} twist angle under different symmetry conditions}

\begin{figure}[!htbp]
  \centering
  \includegraphics[width=13cm]{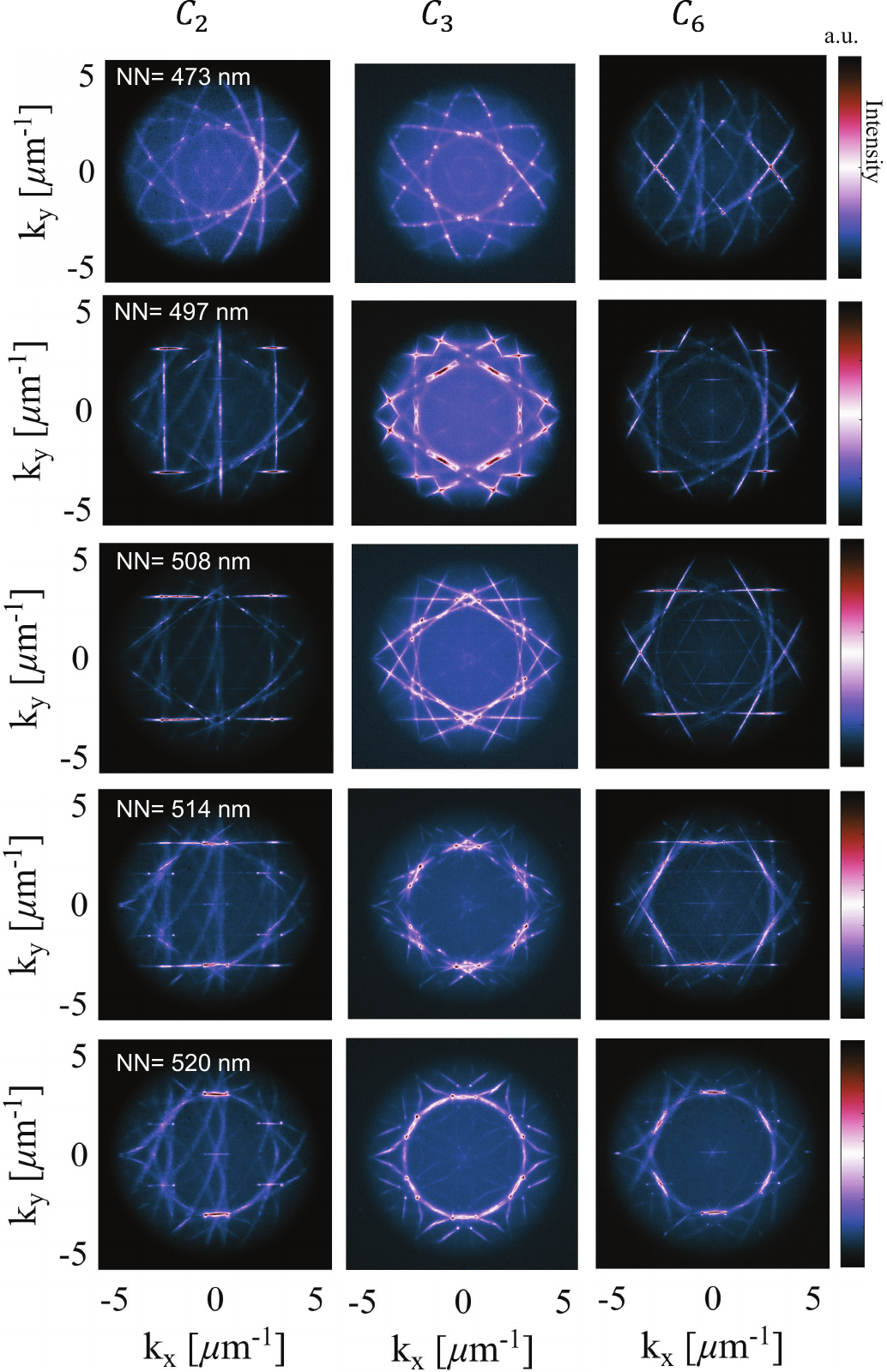}
  \caption{Evolution of lasing emission in k-space with varied periodicity for honeycomb moiré superlattices at a 21.787$^\circ$ twist angle under different symmetry conditions. The nearest-neighbor spacings (NN) between parent particles are written on the images.}
  \label{fig:Hc_period}
\end{figure}
\begin{figure}[H]
  \ContinuedFloat          
  \centering
  \includegraphics[width=13cm]{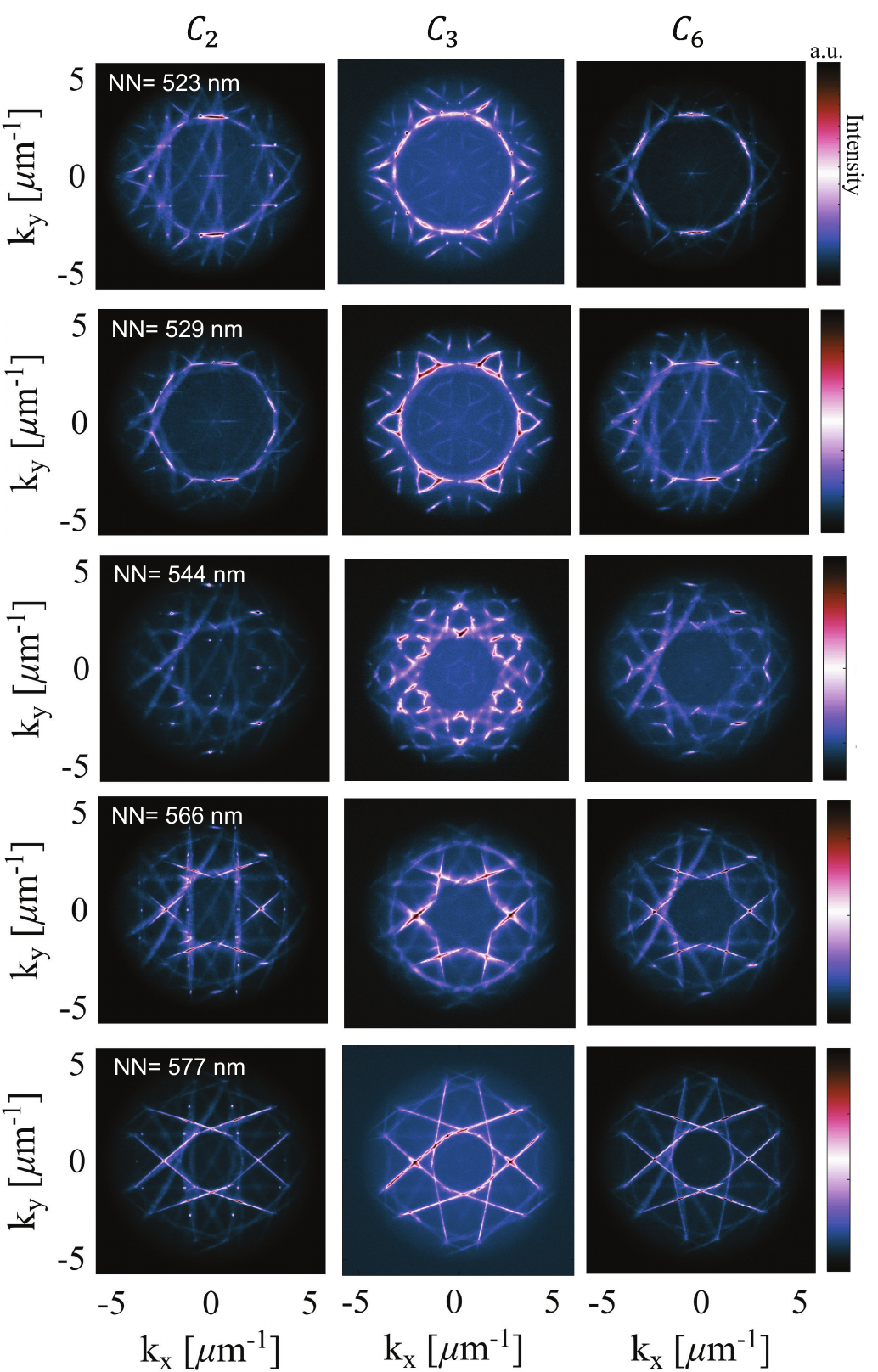}
  \caption{Evolution of lasing emission in k-space with varied periodicity for honeycomb moiré superlattices at a 21.787$^\circ$ twist angle under different symmetry conditions. The nearest-neighbor spacings (NN) between parent particles are written on the images.}
\end{figure}


\Snote{Interference patterns of the lasing emission in \texorpdfstring{$C_{2v}$}{C2v}-symmetric kagome and honeycomb moir\'e superlattices acquired with a Michelson interferometer}

\begin{figure}[!htbp]
  \centering
  \includegraphics[width=16cm]{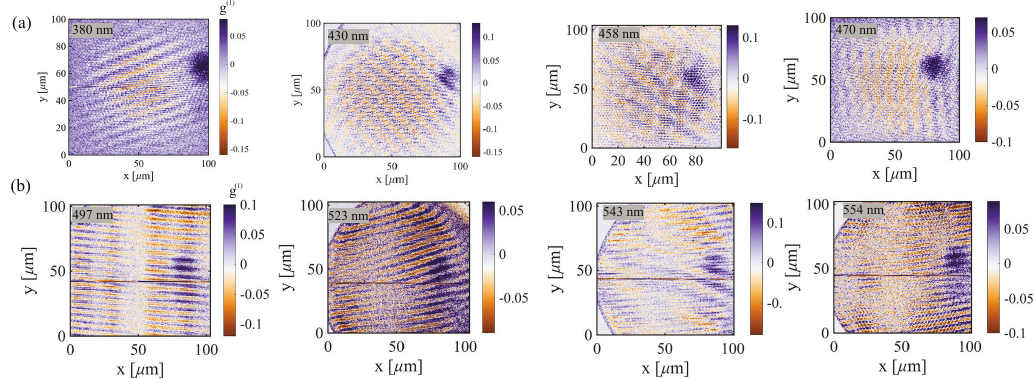}
  \caption{Interference patterns of the lasing emission in (a) kagome and (b) honeycomb moir\'e superlattices acquired with a Michelson interferometer with different nearest-neighbor particle distances of parent lattices denoted in each inset of images. The pump fluence was approximately $0.3~\mathrm{mJ/cm^2}$ for all superlattices.}
  \label{fig:Coherence}
\end{figure}


\Snote{Experimental setup }
\begin{figure}[!htbp]
  \centering
  \includegraphics[width=15cm]{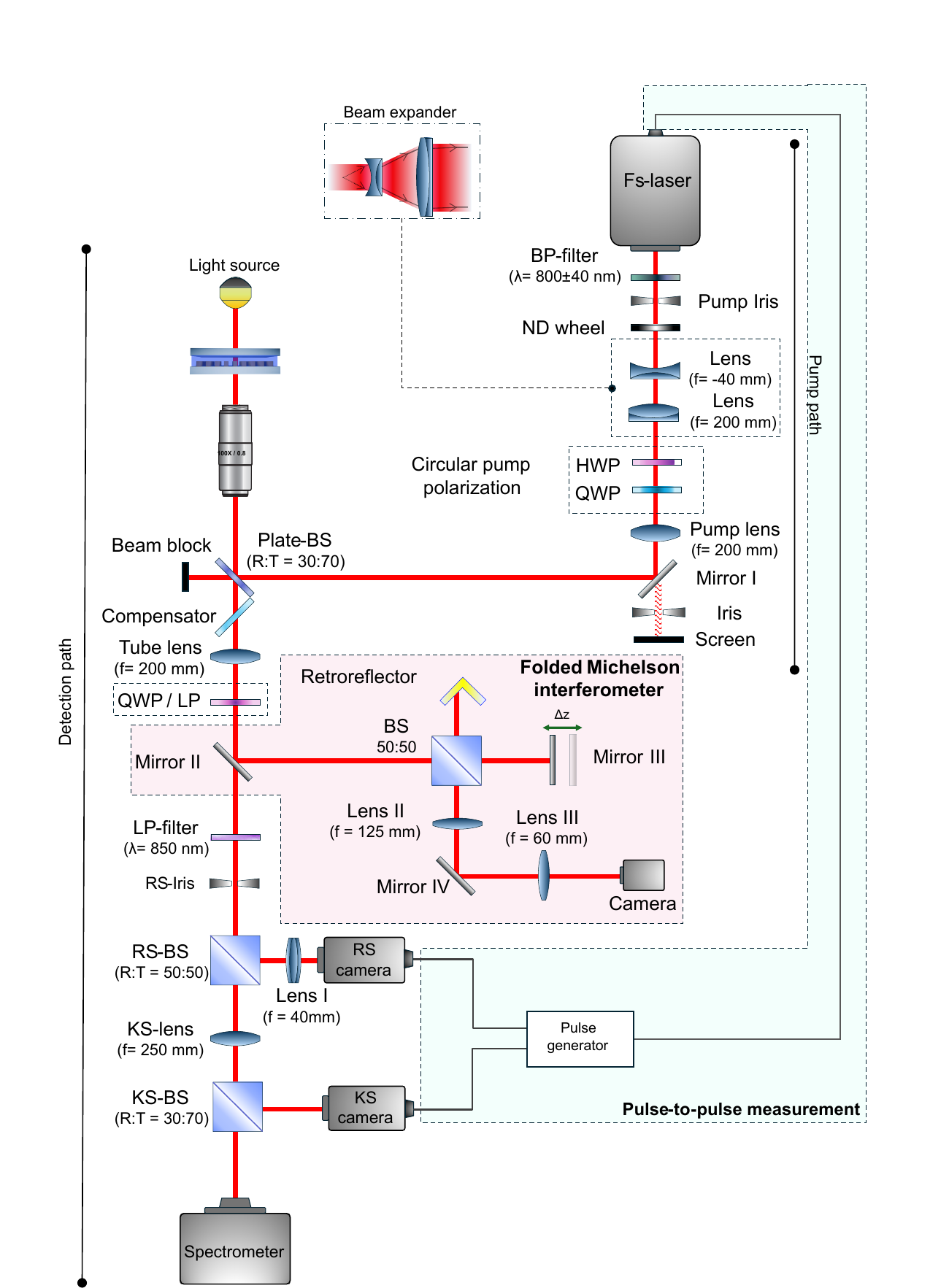}
  \caption{Experimental setup including angle-resolved microscopy, folded Michelson interferometer, and pulse-to-pulse measurement scheme.}
  \label{fig:Exp_setup}
\end{figure}
\Snote{Comparison between CDA-calculated dispersion and lasing energy spectra for horizontal and vertical polarization direction}

\begin{figure}[!htbp]
  \centering
  \includegraphics[width=12cm]{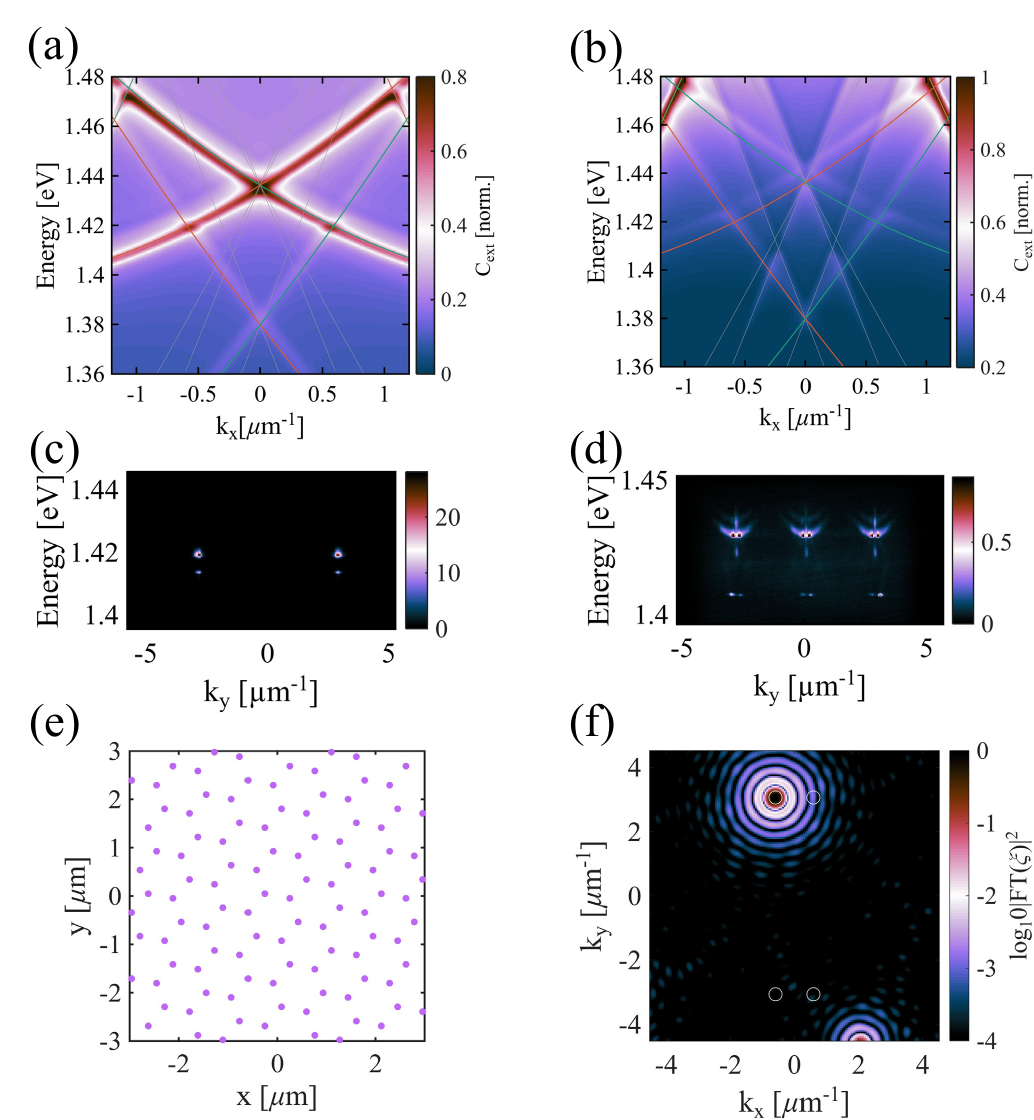}
  \caption{Panels (a) and (b) present the dispersion spectra computed using CDA for the horizontal and vertical polarizations, respectively, for the $C_{2v}$ honeycomb moir\'e lattice with $\theta=21.787^\circ$ and parent periodicity $p=895\,\mathrm{nm}$. In contrast to the conventional procedure where $k_y=0$, the extinction spectra were obtained at a fixed in-plane wavevector component of $k_y=3.06~\mu\mathrm{m}^{-1}$ while scanning $k_x$. Under horizontal polarization, $T$-point modes emerge near $k_x=0.56~\mu\mathrm{m}^{-1}$ (see Fig. 2(g) in the main text, upper panel), whereas under vertical polarization the relevant modes are located in the vicinity of $\Gamma_m$ at $k_x=0$. For comparison, the corresponding ELA modes are superimposed on the calculated spectra. Panels (c) and (d) display the lasing energy spectra for horizontally and vertically polarized emission along $k_y$, respectively. For each $k_y$, the spectrum is obtained by summing the spectrally resolved 2D $k$-space emission on a strip along $k_x$ centered at $k_x=0$. 
  As shown in panel (a), a mode crossing occurs near $k_x=0.52~\mu\mathrm{m}^{-1}$ at an energy of $1.42~\mathrm{eV}$. In the vertically polarized dispersion, a mode is observed at $k_x=0~\mu\mathrm{m}^{-1}$ with an energy of $1.437~\mathrm{eV}$, in good agreement with the measured lasing emission spectrum. Note that the CDA results are clearly shifted in energy compared to the ELA calculations, because the CDA accounts for multiple scattering and radiative interactions between the nanoparticles and the electromagnetic field. Panels (e) and (f) show the influence of moiré-induced scattering on the reciprocal-space ($k$-space) map using the CDA, by removing one of the parent lattices (lattice B) from the moiré structure. Panel (e) shows parent lattice A rotated by $\theta/2$. Panel (f) presents the momentum-space map at the $T$ points at an energy of $1.42\,\mathrm{eV}$, where lasing occurs in the moir\'e structure. As shown, no additional mode pair is observed, consistent with Fig. 2(f) in the main text.}
  \label{fig:CDA_disp}
\end{figure}

\Snote{Single-pulse measurements of kagome moir\'e \texorpdfstring{$C_{6v}$}{C6v}-symmetric lattice}

\begin{figure}[!htbp]
  \centering
  \includegraphics[width=14cm]{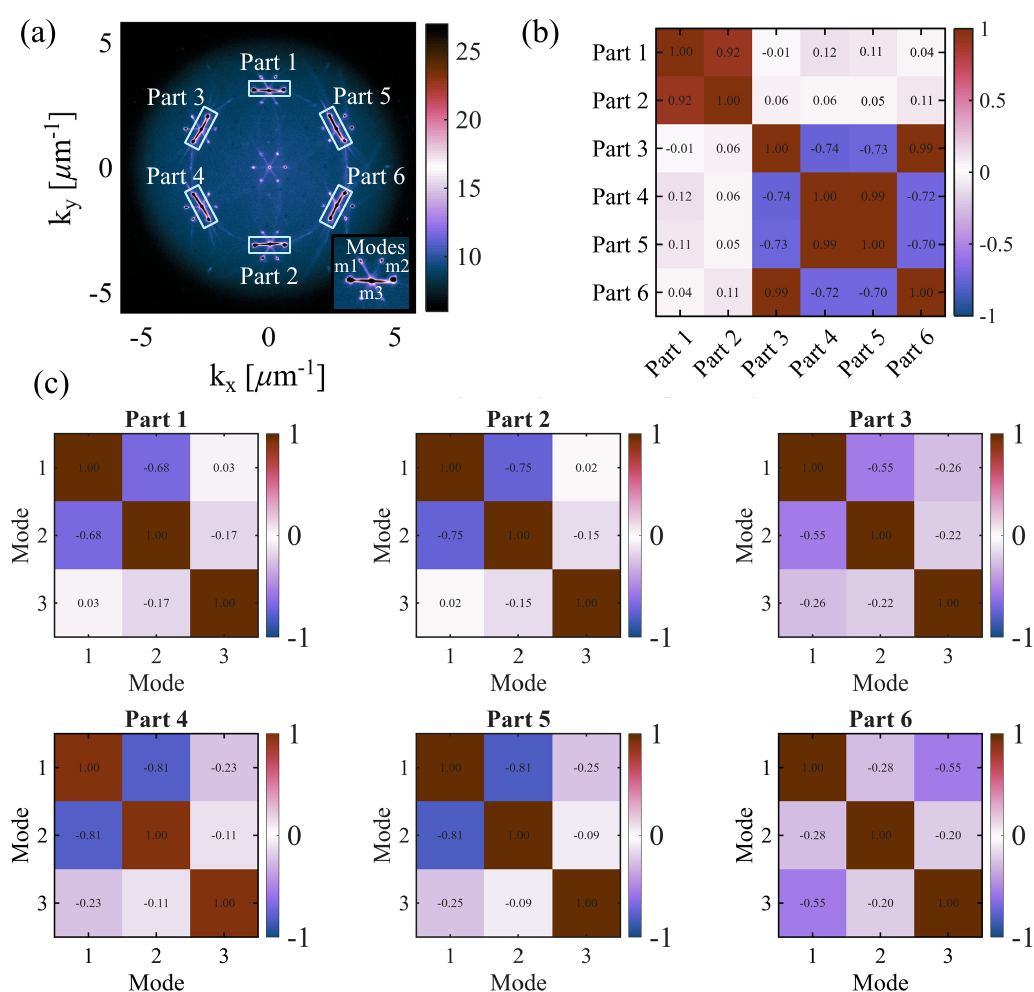}
  \caption{(a) shows the lasing emission in $k$-space, marked with 6 parts, where the intensity of each part is investigated over 100 pulses. (b) shows the map of correlation between parts. The colorscale red (+1) and blue (-1) display complete correlation and anti-correlation, respectively. (c) The mode-to-mode correlations for 6 parts as a map of correlation. }
  \label{fig:KG_p-p_C6}
\end{figure}

\Snote{Single-pulse measurements of honeycomb moir\'e \texorpdfstring{$C_{6v}$}{C6v}-symmetric lattice}

\begin{figure}[!htbp]
  \centering
  \includegraphics[width=14cm]{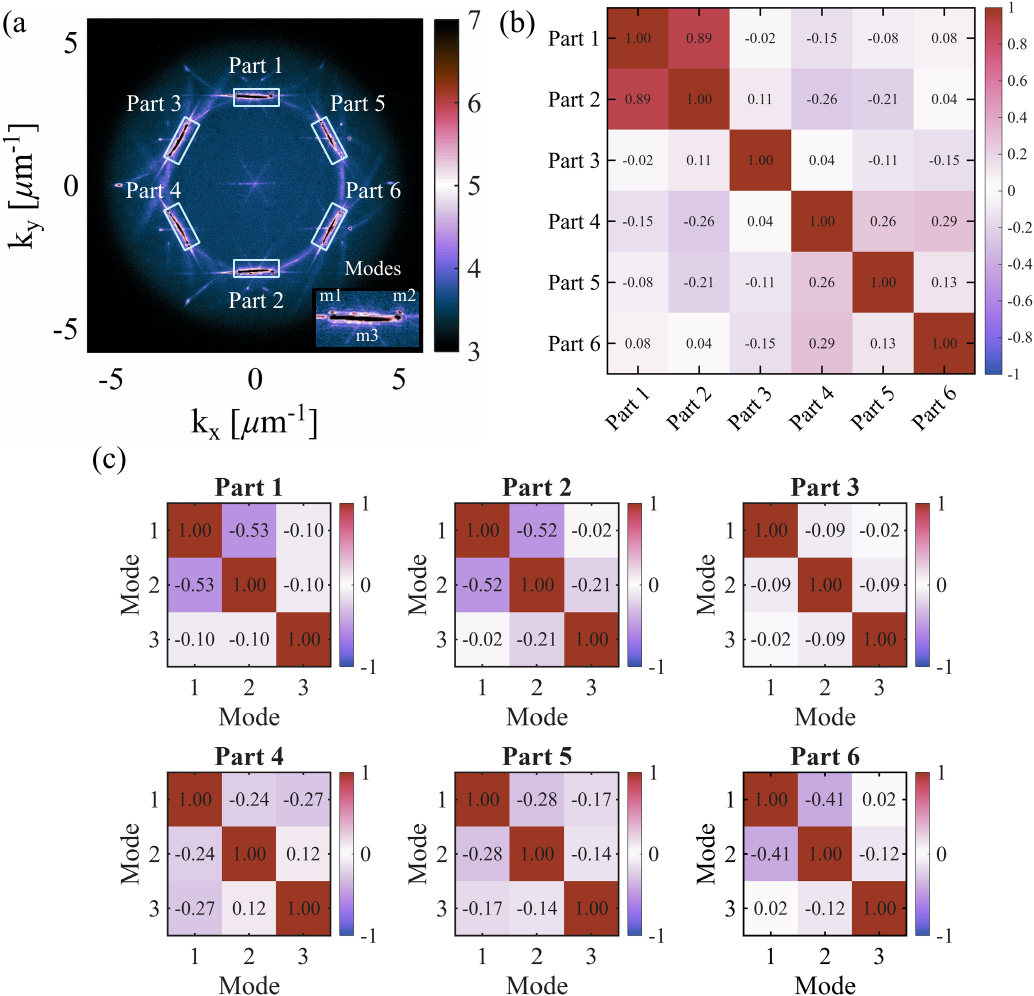}
  \caption{(a) shows the lasing emission in $k$-space, marked with 6 parts, where the intensity of each part is investigated over 100 pulses. (b) shows the map of correlation between parts. The colorscale red (+1) and blue (-1) display complete correlation and anti-correlation, respectively. (c) shows the mode-to-mode correlations for 6 parts. The names of the modes are shown in the panel (a) inset.}
  \label{fig:HC_p-p_C3}
\end{figure}

    \Snote{Single-pulse measurements of honeycomb moir\'e \texorpdfstring{$C_{3v}$}{C3v}-symmetric lattice}

\begin{figure}[!htbp]
  \centering
  \includegraphics[width=14cm]{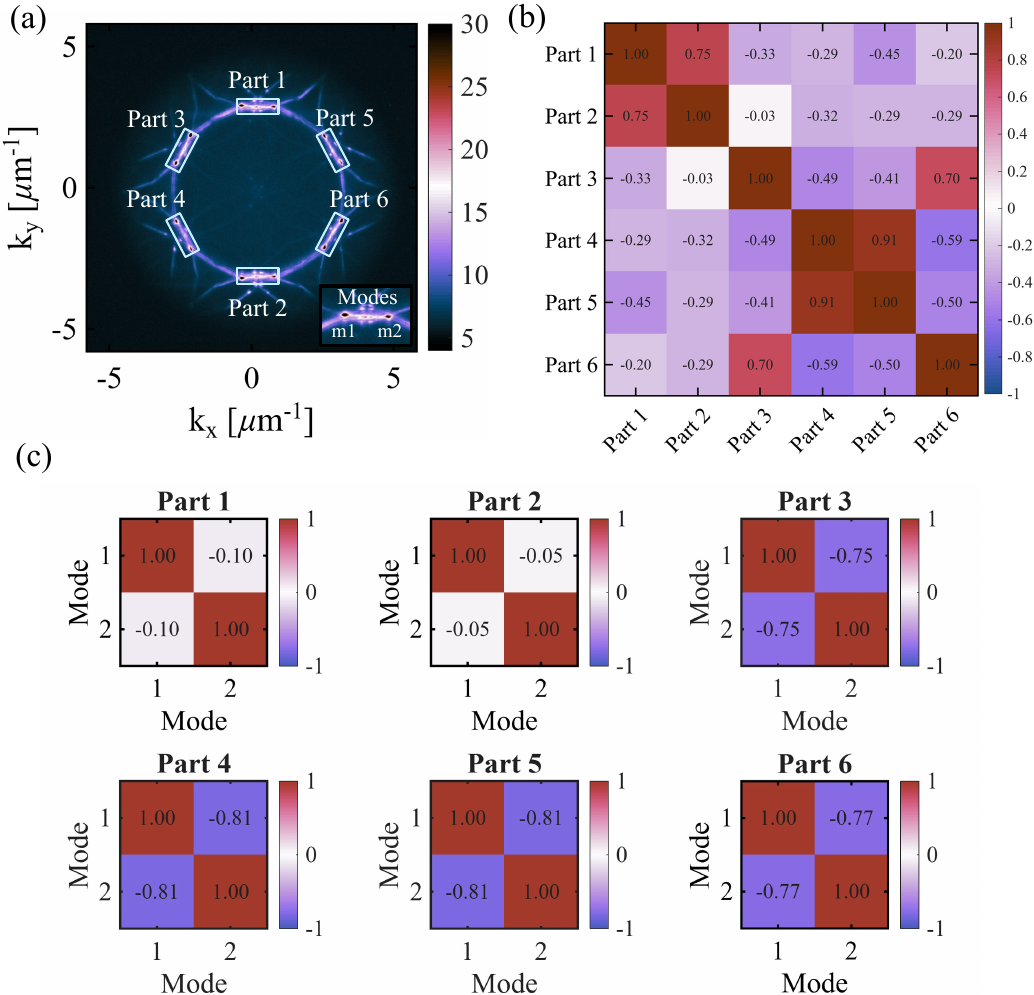}
  \caption{(a) shows the lasing emission in $k$-space, marked with 6 parts, where the intensity of each part is investigated over 100 pulses. (b) shows the map of correlation between parts. The colorscale red (+1) and blue (-1) display complete correlation and anti-correlation, respectively. (c) shows the peak intensity over pulses for different parts.  (d) shows the mode-to-mode correlations for 6 parts. The names of the modes are shown in the inset of panel (a).}
  \label{fig:HC_p-p_C6}
\end{figure}
\clearpage


%% file: arxiv.bbl
\begin{thebibliography}{10}
\expandafter\ifx\csname url\endcsname\relax
  \def\url#1{\texttt{#1}}\fi
\expandafter\ifx\csname urlprefix\endcsname\relax\def\urlprefix{URL }\fi
\providecommand{\bibinfo}[2]{#2}
\providecommand{\eprint}[2][]{\url{#2}}

\bibitem{zhangDielectricPhotonicMoire2026}
\bibinfo{author}{Zhang, M.} \& \bibinfo{author}{Mazur, E.}
\newblock \bibinfo{title}{{{Dielectric}} {{Photonic}} {{Moir\'e}} {{Metamaterials}}}.
\newblock \emph{\bibinfo{journal}{npj Metamaterials}} \textbf{\bibinfo{volume}{2}}, \bibinfo{pages}{20} (\bibinfo{year}{2026}).

\bibitem{oudichEngineeredMoirePhotonic2024}
\bibinfo{author}{Oudich, M.}, \bibinfo{author}{Kong, X.}, \bibinfo{author}{Zhang, T.}, \bibinfo{author}{Qiu, C.} \& \bibinfo{author}{Jing, Y.}
\newblock \bibinfo{title}{{{Engineered}} {{Moir\'e}} {{Photonic}} and {{Phononic}} {{Superlattices}}}.
\newblock \emph{\bibinfo{journal}{Nat. Mater.}} \textbf{\bibinfo{volume}{23}}, \bibinfo{pages}{1169--1178} (\bibinfo{year}{2024}).

\bibitem{chenPerspectiveTwistedPhotonic2021}
\bibinfo{author}{Chen, J.} \emph{et~al.}
\newblock \bibinfo{title}{{{A}} {{Perspective}} of {{Twisted}} {{Photonic}} {{Structures}}}.
\newblock \emph{\bibinfo{journal}{Appl. Phys. Lett.}} \textbf{\bibinfo{volume}{119}}, \bibinfo{pages}{240501} (\bibinfo{year}{2021}).

\bibitem{gromykoUnidirectionalChiralEmission2024}
\bibinfo{author}{Gromyko, D.} \emph{et~al.}
\newblock \bibinfo{title}{{{Unidirectional}} {{Chiral}} {{Emission}} via {{Twisted}} {{Bi}}-{{Layer}} {{Metasurfaces}}}.
\newblock \emph{\bibinfo{journal}{Nat Commun}} \textbf{\bibinfo{volume}{15}}, \bibinfo{pages}{9804} (\bibinfo{year}{2024}).

\bibitem{wuChiralMetamaterialsMoire2018}
\bibinfo{author}{Wu, Z.}, \bibinfo{author}{Liu, Y.}, \bibinfo{author}{Hill, E.~H.} \& \bibinfo{author}{Zheng, Y.}
\newblock \bibinfo{title}{{{Chiral}} {{Metamaterials}} via {{Moir\'e}} {{Stacking}}}.
\newblock \emph{\bibinfo{journal}{Nanoscale}} \textbf{\bibinfo{volume}{10}}, \bibinfo{pages}{18096--18112} (\bibinfo{year}{2018}).

\bibitem{jingObservationBlochFlatbands2025}
\bibinfo{author}{Jing, Q.} \emph{et~al.}
\newblock \bibinfo{title}{{{Observation}} of {{Bloch}} {{Flatbands}} and {{Localized}} {{States}} in {{Moir\'e}} {{Bilayer}} {{Grating}}}.
\newblock \emph{\bibinfo{journal}{Nano Lett.}} \textbf{\bibinfo{volume}{25}}, \bibinfo{pages}{12118--12124} (\bibinfo{year}{2025}).

\bibitem{saadiTailoringFlatbandDispersion2025}
\bibinfo{author}{Saadi, C.} \emph{et~al.}
\newblock \bibinfo{title}{{{Tailoring}} {{Flatband}} {{Dispersion}} in {{Bilayer}} {{Moir\'e}} {{Photonic}} {{Crystals}}}.
\newblock \emph{\bibinfo{journal}{Laser \& Photonics Reviews}} \textbf{\bibinfo{volume}{19}}, \bibinfo{pages}{e01038} (\bibinfo{year}{2025}).

\bibitem{wangOneDimensionalMoireFlatBand2025}
\bibinfo{author}{Wang, Y.} \emph{et~al.}
\newblock \bibinfo{title}{{{One}}-{{Dimensional}} {{Moir\'e}} {{Flat}}-{{Band}} {{Nanolasers}} with {{Stable}} {{Single}}-{{Mode}} {{Emission}}}.
\newblock \emph{\bibinfo{journal}{Nano Lett.}} \textbf{\bibinfo{volume}{25}}, \bibinfo{pages}{16682--16689} (\bibinfo{year}{2025}).

\bibitem{zamaniContrastEnhancedNonlinearImaging2026}
\bibinfo{author}{Zamani, A.} \emph{et~al.}
\newblock \bibinfo{title}{{{Contrast}}-{{Enhanced}} {{Nonlinear}} {{Imaging}} with {{Moir\'e}} {{Flatband}} {{Superlattices}}} (\bibinfo{year}{2026}).
\newblock \bibinfo{note}{\href{https://arxiv.org/abs/2611.03951}{arXiv:2611.03951}}.

\bibitem{quBeamShapingStacked2025}
\bibinfo{author}{Qu, L.} \emph{et~al.}
\newblock \bibinfo{title}{{{Beam}} {{Shaping}} by {{Stacked}} {{Nonlinear}} {{Moir\'e}} {{Metasurfaces}}}.
\newblock \emph{\bibinfo{journal}{Nano Lett.}} \textbf{\bibinfo{volume}{25}}, \bibinfo{pages}{4854--4861} (\bibinfo{year}{2025}).

\bibitem{xuPolarizationmultiplexingMetasurfacesTunable2025}
\bibinfo{author}{Xu, W.} \emph{et~al.}
\newblock \bibinfo{title}{{{Polarization}}-{{Multiplexing}} {{Metasurfaces}} for {{Tunable}} {{Wavefront}} {{Configurations}} via {{Moir\'e}} {{Engineering}}}.
\newblock \emph{\bibinfo{journal}{Photon. Res.}} \textbf{\bibinfo{volume}{13}}, \bibinfo{pages}{2130--2144} (\bibinfo{year}{2025}).

\bibitem{zhangObservationMoirePlasmonic2025}
\bibinfo{author}{Zhang, L.} \emph{et~al.}
\newblock \bibinfo{title}{{{Observation}} of {{Moir\'e}} {{Plasmonic}} {{Skyrmion}} {{Clusters}}}.
\newblock \emph{\bibinfo{journal}{Sci. Adv.}} \textbf{\bibinfo{volume}{11}}, \bibinfo{pages}{eadx0478} (\bibinfo{year}{2025}).

\bibitem{devFreespaceTwistronicsMoire2026}
\bibinfo{author}{Dev, V.} \& \bibinfo{author}{Shen, Y.}
\newblock \bibinfo{title}{{{Freespace}} ``{{Twistronics}}'': {{Moir\'e}} {{Structured}} {{Light}} for {{Optical}} {{Supertopologies}}}.
\newblock \emph{\bibinfo{journal}{Light Sci Appl}} \textbf{\bibinfo{volume}{15}}, \bibinfo{pages}{396} (\bibinfo{year}{2026}).

\bibitem{sortinoLightmatterInteractionsLayered2025}
\bibinfo{author}{Sortino, L.} \emph{et~al.}
\newblock \bibinfo{title}{{{Light}}-{{Matter}} {{Interactions}} in {{Layered}} {{Materials}} and {{Heterostructures}}: {{From}} {{Moir\'e}} {{Physics}} and {{Magneto}}-{{Optical}} {{Effects}} to {{Ultrafast}} {{Dynamics}} and {{Hybrid}} {{Meta}}-{{Photonics}}}.
\newblock \emph{\bibinfo{journal}{2D Mater.}} \textbf{\bibinfo{volume}{12}}, \bibinfo{pages}{033003} (\bibinfo{year}{2025}).

\bibitem{tangWideAngleEmissionCylindrical}
\bibinfo{author}{Tang, M.} \emph{et~al.}
\newblock \bibinfo{title}{{{Wide}}-{{Angle}} {{Emission}} in {{Cylindrical}} {{Moir\'e}} {{Lattices}} {{Enabled}} by {{Rolling}} {{Origami}}}.
\newblock \emph{\bibinfo{journal}{Nano Lett}} \textbf{\bibinfo{volume}{26}}, \bibinfo{pages}{5245--5250} (\bibinfo{year}{2026}).

\bibitem{10.1021/acsaom.6c00471}
\bibinfo{author}{Wang, H.}, \bibinfo{author}{Xu, P.}, \bibinfo{author}{Wei, Z.}, \bibinfo{author}{Nguyen, H.~S.} \& \bibinfo{author}{Zhao, Z.}
\newblock \bibinfo{title}{{{Multiband}} {{High}}-{{Q}} {{Terahertz}} {{Resonances}} in a {{Twisted}} {{Triangular}} {{Moir\'e}} {{Metasurface}}}.
\newblock \emph{\bibinfo{journal}{ACS Applied Optical Materials}}  (\bibinfo{year}{2026}).

\bibitem{ghoshBroadbandContentAdaptiveMoire2026}
\bibinfo{author}{Ghosh, A.}, \bibinfo{author}{Fr{\"o}ch, J.~E.}, \bibinfo{author}{Majumdar, A.} \& \bibinfo{author}{Saragadam, V.}
\newblock \bibinfo{title}{{{Broadband}} {{Content}}-{{Adaptive}} {{Moir\'e}} {{Meta}}-{{Spectrometer}}} (\bibinfo{year}{2026}).
\newblock \bibinfo{note}{\href{https://arxiv.org/abs/2607.17256}{arXiv:2607.17256}}.

\bibitem{moire_BIC}
\bibinfo{author}{Qin, H.} \emph{et~al.}
\newblock \bibinfo{title}{Optical moir{\'e} bound states in the continuum}.
\newblock \emph{\bibinfo{journal}{Nature Communications}} \textbf{\bibinfo{volume}{15}}, \bibinfo{pages}{9080} (\bibinfo{year}{2024}).

\bibitem{photonic_moire}
\bibinfo{author}{Wang, P.} \emph{et~al.}
\newblock \bibinfo{title}{Localization and delocalization of light in photonic moir{\'e} lattices}.
\newblock \emph{\bibinfo{journal}{Nature}} \textbf{\bibinfo{volume}{577}}, \bibinfo{pages}{42--46} (\bibinfo{year}{2020}).

\bibitem{wangChiralOrbitalLasing2026}
\bibinfo{author}{Wang, M.} \emph{et~al.}
\newblock \bibinfo{title}{{{Chiral}} {{Orbital}} {{Lasing}} in a {{Twisted}} {{Bilayer}} {{Metasurface}}}.
\newblock \emph{\bibinfo{journal}{Nat Commun}} \textbf{\bibinfo{volume}{17}}, \bibinfo{pages}{2369} (\bibinfo{year}{2026}).

\bibitem{kimLatticemismatchMoireLaser2026}
\bibinfo{author}{Kim, D.} \emph{et~al.}
\newblock \bibinfo{title}{{{Lattice}}-{{Mismatch}} {{Moire}} {{Laser}} with {{Strong}} {{Flatband}} {{Coupling}}} (\bibinfo{year}{2026}).
\newblock \bibinfo{note}{\href{https://arxiv.org/abs/2601.20272}{arXiv:2601.20272}}.

\bibitem{luanReconfigurableMoireNanolaser2023}
\bibinfo{author}{Luan, H.-Y.}, \bibinfo{author}{Ouyang, Y.-H.}, \bibinfo{author}{Zhao, Z.-W.}, \bibinfo{author}{Mao, W.-Z.} \& \bibinfo{author}{Ma, R.-M.}
\newblock \bibinfo{title}{{{Reconfigurable}} {{Moir\'e}} {{Nanolaser}} {{Arrays}} with {{Phase}} {{Synchronization}}}.
\newblock \emph{\bibinfo{journal}{Nature}} \textbf{\bibinfo{volume}{624}}, \bibinfo{pages}{282--288} (\bibinfo{year}{2023}).

\bibitem{maoMagicangleLasersNanostructured2021}
\bibinfo{author}{Mao, X.-R.}, \bibinfo{author}{Shao, Z.-K.}, \bibinfo{author}{Luan, H.-Y.}, \bibinfo{author}{Wang, S.-L.} \& \bibinfo{author}{Ma, R.-M.}
\newblock \bibinfo{title}{{{Magic}}-{{Angle}} {{Lasers}} in {{Nanostructured}} {{Moir\'e}} {{Superlattice}}}.
\newblock \emph{\bibinfo{journal}{Nat. Nanotechnol.}} \textbf{\bibinfo{volume}{16}}, \bibinfo{pages}{1099--1105} (\bibinfo{year}{2021}).

\bibitem{mouSymmetryEncodedMultiplexedLasing2026}
\bibinfo{author}{Mou, N.} \emph{et~al.}
\newblock \bibinfo{title}{{{Symmetry}}-{{Encoded}} {{Multiplexed}} {{Lasing}} {{Enabled}} by {{Twisted}} {{Moir\'e}} {{Photonic}} {{Coupling}}}.
\newblock \emph{\bibinfo{journal}{ACS Nano}} \textbf{\bibinfo{volume}{20}}, \bibinfo{pages}{20543--20551} (\bibinfo{year}{2026}).

\bibitem{raunGaNMagicAngle2023}
\bibinfo{author}{Raun, A.}, \bibinfo{author}{Tang, H.}, \bibinfo{author}{Ni, X.}, \bibinfo{author}{Mazur, E.} \& \bibinfo{author}{Hu, E.~L.}
\newblock \bibinfo{title}{{{GaN}} {{Magic}} {{Angle}} {{Laser}} in a {{Merged}} {{Moir\'e}} {{Photonic}} {{Crystal}}}.
\newblock \emph{\bibinfo{journal}{ACS Photonics}} \textbf{\bibinfo{volume}{10}}, \bibinfo{pages}{3001--3007} (\bibinfo{year}{2023}).

\bibitem{wangLargeangleTwistedPhotonic2024}
\bibinfo{author}{Wang, Y.}, \bibinfo{author}{Tian, F.}, \bibinfo{author}{Huang, W.} \& \bibinfo{author}{Zhou, T.}
\newblock \bibinfo{title}{{{Large}}-{{Angle}} {{Twisted}} {{Photonic}} {{Crystal}} {{Semiconductor}} {{Nanolasers}} with {{Ultra}}-{{Low}} {{Thresholds}} {{Operating}} in the {{C}}-{{Band}}} (\bibinfo{year}{2024}).
\newblock \bibinfo{note}{\href{https://arxiv.org/abs/2411.14772}{arXiv:2411.14772}}.

\bibitem{qianLasingMoireTrapped2024}
\bibinfo{author}{Qian, C.} \emph{et~al.}
\newblock \bibinfo{title}{{{Lasing}} of {{Moir\'e}} {{Trapped}} {{MoSe}}\textsubscript{2} /{{WSe}}\textsubscript{2} {{Interlayer}} {{Excitons}} {{Coupled}} to a {{Nanocavity}}}.
\newblock \emph{\bibinfo{journal}{Sci. Adv.}} \textbf{\bibinfo{volume}{10}}, \bibinfo{pages}{eadk6359} (\bibinfo{year}{2024}).

\bibitem{arjasHighTopologicalCharge2024}
\bibinfo{author}{Arjas, K.}, \bibinfo{author}{Taskinen, J.~M.}, \bibinfo{author}{Heilmann, R.}, \bibinfo{author}{Salerno, G.} \& \bibinfo{author}{T{\"o}rm{\"a}, P.}
\newblock \bibinfo{title}{{{High}} {{Topological}} {{Charge}} {{Lasing}} in {{Quasicrystals}}}.
\newblock \emph{\bibinfo{journal}{Nat Commun}} \textbf{\bibinfo{volume}{15}}, \bibinfo{pages}{9544} (\bibinfo{year}{2024}).

\bibitem{fasanelliSymmetryDeterminedLasingIncommensurate2024}
\bibinfo{author}{Fasanelli, F.~M.}, \bibinfo{author}{{Freire-Fern{\'a}ndez}, F.} \& \bibinfo{author}{Odom, T.~W.}
\newblock \bibinfo{title}{{{Symmetry}}-{{Determined}} {{Lasing}} from {{Incommensurate}} {{Moir\'e}} {{Nanoparticle}} {{Lattices}}}.
\newblock \emph{\bibinfo{journal}{Advanced Optical Materials}} \textbf{\bibinfo{volume}{12}}, \bibinfo{pages}{2400797} (\bibinfo{year}{2024}).

\bibitem{guanFarfieldCouplingMoire2023}
\bibinfo{author}{Guan, J.} \emph{et~al.}
\newblock \bibinfo{title}{{{Far}}-{{Field}} {{Coupling}} {{Between}} {{Moir\'e}} {{Photonic}} {{Lattices}}}.
\newblock \emph{\bibinfo{journal}{Nat. Nanotechnol.}} \textbf{\bibinfo{volume}{18}}, \bibinfo{pages}{514--520} (\bibinfo{year}{2023}).

\bibitem{tanSymmetryGuidedEngineeringPolarization2024}
\bibinfo{author}{Tan, M. J.~H.}, \bibinfo{author}{{Freire-Fern{\'a}ndez}, F.} \& \bibinfo{author}{Odom, T.~W.}
\newblock \bibinfo{title}{{{Symmetry}}-{{Guided}} {{Engineering}} of {{Polarization}} by {{2D}} {{Moir\'e}} {{Metasurfaces}}}.
\newblock \emph{\bibinfo{journal}{ACS Nano}} \textbf{\bibinfo{volume}{18}}, \bibinfo{pages}{23181--23188} (\bibinfo{year}{2024}).

\bibitem{karademirLasingSlowPlasmon2015}
\bibinfo{author}{Karademir, E.}, \bibinfo{author}{Balci, S.}, \bibinfo{author}{Kocabas, C.} \& \bibinfo{author}{Aydinli, A.}
\newblock \bibinfo{title}{{{Lasing}} in a {{Slow}} {{Plasmon}} {{Moir\'e}} {{Cavity}}}.
\newblock \emph{\bibinfo{journal}{ACS Photonics}} \textbf{\bibinfo{volume}{2}}, \bibinfo{pages}{805--809} (\bibinfo{year}{2015}).

\bibitem{WANG2018303}
\bibinfo{author}{Wang, W.} \emph{et~al.}
\newblock \bibinfo{title}{{{The}} {{Rich}} {{Photonic}} {{World}} of {{Plasmonic}} {{Nanoparticle}} {{Arrays}}}.
\newblock \emph{\bibinfo{journal}{Materials Today}} \textbf{\bibinfo{volume}{21}}, \bibinfo{pages}{303--314} (\bibinfo{year}{2018}).

\bibitem{kravets_plasmonic_2018}
\bibinfo{author}{Kravets, V.~G.}, \bibinfo{author}{Kabashin, A.~V.}, \bibinfo{author}{Barnes, W.~L.} \& \bibinfo{author}{Grigorenko, A.~N.}
\newblock \bibinfo{title}{{{Plasmonic}} {{Surface}} {{Lattice}} {{Resonances}}: {{A}} {{Review}} of {{Properties}} and {{Applications}}}.
\newblock \emph{\bibinfo{journal}{Chemical Reviews}} \textbf{\bibinfo{volume}{118}}, \bibinfo{pages}{5912--5951} (\bibinfo{year}{2018}).

\bibitem{guo_lasing_2019}
\bibinfo{author}{Guo, R.}, \bibinfo{author}{Nečada, M.}, \bibinfo{author}{Hakala, T.~K.}, \bibinfo{author}{Väkeväinen, A.~I.} \& \bibinfo{author}{Törmä, P.}
\newblock \bibinfo{title}{{{Lasing}} at {{K}} {{Points}} of a {{Honeycomb}} {{Plasmonic}} {{Lattice}}}.
\newblock \emph{\bibinfo{journal}{Physical Review Letters}} \textbf{\bibinfo{volume}{122}}, \bibinfo{pages}{013901} (\bibinfo{year}{2019}).

\bibitem{kittelIntroductionSolidState2004}
\bibinfo{author}{Kittel, C.}
\newblock \emph{\bibinfo{title}{{{Introduction}} to {{Solid}} {{State}} {{Physics}}}} (\bibinfo{publisher}{Wiley}, \bibinfo{year}{2004}).

\bibitem{vaskinLightemittingMetasurfaces2019}
\bibinfo{author}{Vaskin, A.}, \bibinfo{author}{Kolkowski, R.}, \bibinfo{author}{Koenderink, A.~F.} \& \bibinfo{author}{Staude, I.}
\newblock \bibinfo{title}{{{Light}}-{{Emitting}} {{Metasurfaces}}}.
\newblock \emph{\bibinfo{journal}{Nanophotonics}} \textbf{\bibinfo{volume}{8}}, \bibinfo{pages}{1151--1198} (\bibinfo{year}{2019}).

\bibitem{cherquiPlasmonicSurfaceLattice2019}
\bibinfo{author}{Cherqui, C.}, \bibinfo{author}{Bourgeois, M.~R.}, \bibinfo{author}{Wang, D.} \& \bibinfo{author}{Schatz, G.~C.}
\newblock \bibinfo{title}{{{Plasmonic}} {{Surface}} {{Lattice}} {{Resonances}}: {{Theory}} and {{Computation}}}.
\newblock \emph{\bibinfo{journal}{Accounts of Chemical Research}} \textbf{\bibinfo{volume}{52}}, \bibinfo{pages}{2548--2558} (\bibinfo{year}{2019}).

\bibitem{egamiBraggPeaksStructural2003}
\bibinfo{author}{Egami, T.} \& \bibinfo{author}{Billinge, S. J.~L.}
\newblock \emph{\bibinfo{title}{{{Underneath}} the {{Bragg}} {{Peaks}}: {{Structural}} {{Analysis}} of {{Complex}} {{Materials}}}} (\bibinfo{publisher}{Elsevier}, \bibinfo{year}{2003}).

\bibitem{perkinsSymmetryPreservationCommensurate2025}
\bibinfo{author}{Perkins, D. T.~S.}
\newblock \bibinfo{title}{{{Symmetry}} {{Preservation}} in {{Commensurate}} {{Twisted}} {{Bilayers}}}.
\newblock \emph{\bibinfo{journal}{Phys. Rev. B}} \textbf{\bibinfo{volume}{112}}, \bibinfo{pages}{035410} (\bibinfo{year}{2025}).

\bibitem{crastodelimaDoubleFlatBands2019}
\bibinfo{author}{Crasto De~Lima, F.}, \bibinfo{author}{Miwa, R.~H.} \& \bibinfo{author}{Su{\'a}rez~Morell, E.}
\newblock \bibinfo{title}{{{Double}} {{Flat}} {{Bands}} in {{Kagome}} {{Twisted}} {{Bilayers}}}.
\newblock \emph{\bibinfo{journal}{Physical Review B}} \textbf{\bibinfo{volume}{100}}, \bibinfo{pages}{155421} (\bibinfo{year}{2019}).

\bibitem{wanHigherorderBandTopology2025}
\bibinfo{author}{Wan, X.} \emph{et~al.}
\newblock \bibinfo{title}{{{Higher}}-{{Order}} {{Band}} {{Topology}} in a {{Twisted}} {{Bilayer}} {{Kagome}} {{Lattice}}}.
\newblock \emph{\bibinfo{journal}{Physical Review B}} \textbf{\bibinfo{volume}{111}}, \bibinfo{pages}{085137} (\bibinfo{year}{2025}).

\bibitem{juarezMPointLasingHexagonal2022}
\bibinfo{author}{Juarez, X.~G.} \emph{et~al.}
\newblock \bibinfo{title}{{{M}}-{{Point}} {{Lasing}} in {{Hexagonal}} and {{Honeycomb}} {{Plasmonic}} {{Lattices}}}.
\newblock \emph{\bibinfo{journal}{ACS Photonics}} \textbf{\bibinfo{volume}{9}}, \bibinfo{pages}{52--58} (\bibinfo{year}{2022}).

\bibitem{zhengCircularlyPolarizedPolariton2026}
\bibinfo{author}{Zheng, Z.} \emph{et~al.}
\newblock \bibinfo{title}{{{Circularly}} {{Polarized}} {{Polariton}} {{Lasing}} from {{Spin}}-{{Momentum}} {{Locking}} in {{Deformed}} {{Plasmonic}} {{Kagome}} {{Cavities}}}.
\newblock \emph{\bibinfo{journal}{Advanced Materials}} \textbf{\bibinfo{volume}{38}}, \bibinfo{pages}{e14310} (\bibinfo{year}{2026}).

\bibitem{sakodaOpticalPropertiesPhotonic2005}
\bibinfo{author}{Sakoda, K.}
\newblock \emph{\bibinfo{title}{{{Optical}} {{Properties}} of {{Photonic}} {{Crystals}}}}.
\newblock No.~\bibinfo{number}{80} in \bibinfo{series}{Springer Series in Optical Sciences} (\bibinfo{publisher}{Springer}, \bibinfo{address}{Berlin ; New York}, \bibinfo{year}{2005}), \bibinfo{edition}{2nd} edn.

\bibitem{moilanen_electrical_2025}
\bibinfo{author}{Moilanen, A.~J.}, \bibinfo{author}{Cavigelli, M.}, \bibinfo{author}{Taniguchi, T.}, \bibinfo{author}{Watanabe, K.} \& \bibinfo{author}{Novotny, L.}
\newblock \bibinfo{title}{{{Electrical}} {{Control}} of {{Photoluminescence}} in {{2D}} {{Semiconductors}} {{Coupled}} to {{Plasmonic}} {{Lattices}}}.
\newblock \emph{\bibinfo{journal}{ACS Nano}} \textbf{\bibinfo{volume}{19}}, \bibinfo{pages}{4731--4738} (\bibinfo{year}{2025}).

\bibitem{dorey_transferable_2025}
\bibinfo{author}{Dorey, F.} \emph{et~al.}
\newblock \bibinfo{title}{{{Transferable}} {{Plasmonic}} {{Arrays}} {{Enabling}} {{Strong}} {{Coupling}} with {{Layered}} {{Perovskites}} in an {{Active}} {{Diode}} {{Architecture}}}.
\newblock \emph{\bibinfo{journal}{Nano Letters}} \textbf{\bibinfo{volume}{26}}, \bibinfo{pages}{1616--1624} (\bibinfo{year}{2026}).

\bibitem{lubinQuasiperiodicMoirePlasmonic2013}
\bibinfo{author}{Lubin, S.~M.}, \bibinfo{author}{Hryn, A.~J.}, \bibinfo{author}{Huntington, M.~D.}, \bibinfo{author}{Engel, C.~J.} \& \bibinfo{author}{Odom, T.~W.}
\newblock \bibinfo{title}{{{Quasiperiodic}} {{Moir\'e}} {{Plasmonic}} {{Crystals}}}.
\newblock \emph{\bibinfo{journal}{ACS Nano}} \textbf{\bibinfo{volume}{7}}, \bibinfo{pages}{11035--11042} (\bibinfo{year}{2013}).

\bibitem{lubinHighRotationalSymmetryLattices2012}
\bibinfo{author}{Lubin, S.~M.}, \bibinfo{author}{Zhou, W.}, \bibinfo{author}{Hryn, A.~J.}, \bibinfo{author}{Huntington, M.~D.} \& \bibinfo{author}{Odom, T.~W.}
\newblock \bibinfo{title}{{{High}}-{{Rotational}} {{Symmetry}} {{Lattices}} {{Fabricated}} by {{Moir\'e}} {{Nanolithography}}}.
\newblock \emph{\bibinfo{journal}{Nano Lett.}} \textbf{\bibinfo{volume}{12}}, \bibinfo{pages}{4948--4952} (\bibinfo{year}{2012}).

\bibitem{wuTunableMultibandMetasurfaces2015}
\bibinfo{author}{Wu, Z.}, \bibinfo{author}{Chen, K.}, \bibinfo{author}{Menz, R.}, \bibinfo{author}{Nagao, T.} \& \bibinfo{author}{Zheng, Y.}
\newblock \bibinfo{title}{{{Tunable}} {{Multiband}} {{Metasurfaces}} by {{Moir\'e}} {{Nanosphere}} {{Lithography}}}.
\newblock \emph{\bibinfo{journal}{Nanoscale}} \textbf{\bibinfo{volume}{7}}, \bibinfo{pages}{20391--20396} (\bibinfo{year}{2015}).

\bibitem{yurkin_discrete_2007}
\bibinfo{author}{Yurkin, M.~A.} \& \bibinfo{author}{Hoekstra, A.~G.}
\newblock \bibinfo{title}{{{The}} {{Discrete}} {{Dipole}} {{Approximation}}: {{An}} {{Overview}} and {{Recent}} {{Developments}}}.
\newblock \emph{\bibinfo{journal}{Journal of Quantitative Spectroscopy and Radiative Transfer}} \textbf{\bibinfo{volume}{106}}, \bibinfo{pages}{558--589} (\bibinfo{year}{2007}).

\bibitem{markelExtinctionScatteringAbsorption2019}
\bibinfo{author}{Markel, V.~A.}
\newblock \bibinfo{title}{{{Extinction}}, {{Scattering}} and {{Absorption}} of {{Electromagnetic}} {{Waves}} in the {{Coupled}}-{{Dipole}} {{Approximation}}}.
\newblock \emph{\bibinfo{journal}{Journal of Quantitative Spectroscopy and Radiative Transfer}} \textbf{\bibinfo{volume}{236}}, \bibinfo{pages}{106611} (\bibinfo{year}{2019}).

\bibitem{martikainenCoupledDipoleApproximation2017}
\bibinfo{author}{Martikainen, J.-P.}, \bibinfo{author}{Moilanen, A.~J.} \& \bibinfo{author}{T{\"o}rm{\"a}, P.}
\newblock \bibinfo{title}{{{Coupled}} {{Dipole}} {{Approximation}} {{Across}} the $\gamma$-{{Point}} in a {{Finite}}-{{Sized}} {{Nanoparticle}} {{Array}}}.
\newblock \emph{\bibinfo{journal}{Phil. Trans. R. Soc. A}} \textbf{\bibinfo{volume}{375}}, \bibinfo{pages}{20160316} (\bibinfo{year}{2017}).

\bibitem{johnsonOpticalConstantsNoble1972}
\bibinfo{author}{Johnson, P.~B.} \& \bibinfo{author}{Christy, R.~W.}
\newblock \bibinfo{title}{{{Optical}} {{Constants}} of the {{Noble}} {{Metals}}}.
\newblock \emph{\bibinfo{journal}{Phys. Rev. B}} \textbf{\bibinfo{volume}{6}}, \bibinfo{pages}{4370--4379} (\bibinfo{year}{1972}).

\end{thebibliography}


\begin{thebibliography}{10}
\providecommand{\natexlab}[1]{#1}
\providecommand{\url}[1]{\texttt{#1}}
\expandafter\ifx\csname urlstyle\endcsname\relax
  \providecommand{\doi}[1]{doi: #1}\else
  \providecommand{\doi}{doi: \begingroup \urlstyle{rm}\Url}\fi

\bibitem[Mele(2010)]{meleCommensurationInterlayerCoherence2010}
E.~J. Mele.
\newblock {{Commensuration}} and {{Interlayer}} {{Coherence}} in {{Twisted}} {{Bilayer}} {{Graphene}}.
\newblock \emph{Physical Review B}, 81\penalty0 (16):\penalty0 161405, April 2010.
\newblock ISSN 1098-0121, 1550-235X.
\newblock \doi{10.1103/PhysRevB.81.161405}.

\bibitem[{Lopes~dos~Santos} et~al.(2007){Lopes~dos~Santos}, Peres, and Castro~Neto]{lopesdossantosGrapheneBilayerTwist2007}
J.~M.~B. {Lopes~dos~Santos}, N.~M.~R. Peres, and A.~H. Castro~Neto.
\newblock {{Graphene}} {{Bilayer}} with a {{Twist}}: {{Electronic}} {{Structure}}.
\newblock \emph{Physical Review Letters}, 99\penalty0 (25):\penalty0 256802, December 2007.
\newblock ISSN 0031-9007, 1079-7114.
\newblock \doi{10.1103/PhysRevLett.99.256802}.

\bibitem[Lopes Dos~Santos et~al.(2012)Lopes Dos~Santos, Peres, and Castro~Neto]{lopesdossantosContinuumModelTwisted2012}
J.~M.~B. Lopes Dos~Santos, N.~M.~R. Peres, and A.~H. Castro~Neto.
\newblock {{Continuum}} {{Model}} of the {{Twisted}} {{Graphene}} {{Bilayer}}.
\newblock \emph{Physical Review B}, 86\penalty0 (15):\penalty0 155449, October 2012.
\newblock ISSN 1098-0121, 1550-235X.
\newblock \doi{10.1103/PhysRevB.86.155449}.

\bibitem[Zou et~al.(2018)Zou, Po, Vishwanath, and Senthil]{zouBandStructureTwisted2018}
Liujun Zou, Hoi~Chun Po, Ashvin Vishwanath, and T.~Senthil.
\newblock {{Band}} {{Structure}} of {{Twisted}} {{Bilayer}} {{Graphene}}: {{Emergent}} {{Symmetries}}, {{Commensurate}} {{Approximants}}, and {{Wannier}} {{Obstructions}}.
\newblock \emph{Physical Review B}, 98\penalty0 (8):\penalty0 085435, August 2018.
\newblock ISSN 2469-9950, 2469-9969.
\newblock \doi{10.1103/PhysRevB.98.085435}.

\bibitem[Shallcross et~al.(2008)Shallcross, Sharma, and Pankratov]{shallcrossQuantumInterferenceTwist2008}
S.~Shallcross, S.~Sharma, and O.~A. Pankratov.
\newblock {{Quantum}} {{Interference}} at the {{Twist}} {{Boundary}} in {{Graphene}}.
\newblock \emph{Physical Review Letters}, 101\penalty0 (5):\penalty0 056803, August 2008.
\newblock ISSN 0031-9007, 1079-7114.
\newblock \doi{10.1103/PhysRevLett.101.056803}.

\bibitem[Shallcross et~al.(2010)Shallcross, Sharma, Kandelaki, and Pankratov]{shallcrossElectronicStructureTurbostratic2010}
S.~Shallcross, S.~Sharma, E.~Kandelaki, and O.~A. Pankratov.
\newblock {{Electronic}} {{Structure}} of {{Turbostratic}} {{Graphene}}.
\newblock \emph{Physical Review B}, 81\penalty0 (16):\penalty0 165105, April 2010.
\newblock ISSN 1098-0121, 1550-235X.
\newblock \doi{10.1103/PhysRevB.81.165105}.

\bibitem[Scheer et~al.(2022)Scheer, Gu, and Lian]{scheerMagicAnglesTwisted2022}
Michael~G. Scheer, Kaiyuan Gu, and Biao Lian.
\newblock {{Magic}} {{Angles}} in {{Twisted}} {{Bilayer}} {{Graphene}} near {{Commensuration}}: {{Towards}} a {{Hypermagic}} {{Regime}}.
\newblock \emph{Physical Review B}, 106\penalty0 (11):\penalty0 115418, September 2022.
\newblock ISSN 2469-9950, 2469-9969.
\newblock \doi{10.1103/PhysRevB.106.115418}.

\bibitem[Egami and Billinge(2003)]{egamiBraggPeaksStructural2003}
Takeshi Egami and Simon J.~L. Billinge.
\newblock \emph{{{Underneath}} the {{Bragg}} {{Peaks}}: {{Structural}} {{Analysis}} of {{Complex}} {{Materials}}}.
\newblock Elsevier, October 2003.
\newblock ISBN 978-0-08-042698-3.

\bibitem[Vaskin et~al.(2019)Vaskin, Kolkowski, Koenderink, and Staude]{vaskinLightemittingMetasurfaces2019}
Aleksandr Vaskin, Radoslaw Kolkowski, A.~Femius Koenderink, and Isabelle Staude.
\newblock {{Light}}-{{Emitting}} {{Metasurfaces}}.
\newblock \emph{Nanophotonics}, 8\penalty0 (7):\penalty0 1151--1198, July 2019.
\newblock ISSN 2192-8614.
\newblock \doi{10.1515/nanoph-2019-0110}.

\bibitem[Lehikoinen et~al.(2026)Lehikoinen, Heilmann, Dahlberg, Härmä, Mahmoudi, Dutta, Daskalakis, and Törmä]{lehikoinenFlatBandsDiffraction2026}
Joel Lehikoinen, Rebecca Heilmann, Aron J.~J. Dahlberg, Eero Härmä, Malek Mahmoudi, Arpan Dutta, Konstantinos~S. Daskalakis, and Päivi Törmä.
\newblock {{Flat}} {{Bands}} from {{Diffraction}} in {{Periodic}} {{Systems}}.
\newblock \emph{Phys. Rev. Res.}, Oct 2026.
\newblock \doi{10.1103/4mrb-7xyk}.
\newblock URL \url{https://link.aps.org/doi/10.1103/4mrb-7xyk}.

\end{thebibliography}
